\documentclass[11pt,a4paper]{article}

\usepackage[margin=1in]{geometry}
\usepackage[utf8]{inputenc}
\usepackage[T1]{fontenc}
\usepackage{amsmath,amssymb}
\usepackage{graphicx}
\usepackage{booktabs}
\usepackage{tabularx}
\usepackage{multirow}
\usepackage{siunitx}
\usepackage[version=4]{mhchem}
\usepackage{xcolor}
\usepackage{caption}
\usepackage{subcaption}
\usepackage[section]{placeins}
\usepackage{float}
\usepackage{comment}
\usepackage{setspace}
\usepackage{enumitem}
\usepackage[numbers,sort&compress]{natbib}
\usepackage[colorlinks=true,linkcolor=blue,citecolor=blue,urlcolor=blue]{hyperref}

\DeclareSIUnit{\mAhcmsq}{\milli\ampere\hour\per\centi\meter\squared}
\DeclareSIUnit{\mAcmsq}{\milli\ampere\per\centi\meter\squared}
\graphicspath{{figures/}{notebook_figures/}}

\newcommand{\maybegraphics}[2][]{%
  \IfFileExists{#2}{\includegraphics[#1]{#2}}{%
    \fbox{\parbox[c][0.22\textheight][c]{0.92\linewidth}{\centering Missing figure file: \texttt{\detokenize{#2}}. Upload the figure or replace this box.}}%
  }%
}

\title{Blended and Bilayer NMC622/LFP Cathodes for Increasing Fast-Charge Capacity and Improving the Lithium-Plating Margin in Li-ion Full Cells}
\author{
  Fiyanshu Kaka\textsuperscript{1,3*}\thanks{Corresponding author: \texttt{fiyanshukaka@gmail.com}}, 
  Colin Please\textsuperscript{1}, 
  Patrick Grant\textsuperscript{2}, Jon Chapman\textsuperscript{1}
}
\date{
  \textsuperscript{1}Mathematical Institute, University of Oxford, Andrew Wiles Building, Woodstock Road, Oxford, OX2 6GG, United Kingdom\\
  \textsuperscript{2}Department of Materials, University of Oxford, Oxford, OX1 3PH, United Kingdom\\[0.5em]
  \textsuperscript{3} The Faraday Institution, Quad One, Harwell Science and Innovation Campus, Didcot OX11 0RA, United Kingdom\\
  \today
}

\begin{document}
\doublespacing
\maketitle

\begin{abstract}

Cathode structuring can increase delivered areal capacity during fast charging. Here, we assess how cathode architecture also affects the thermodynamic tendency for lithium plating at the graphite negative electrode. Full-cell simulations compared single-material, blended and bilayer cathodes of lithium nickel
manganese cobalt oxide (NMC) and lithium iron phosphate (LFP), matched in
theoretical positive-electrode areal capacity. During fast charging, selected
bilayers with NMC next to the separator increased delivered areal capacity but
reduced plating margin relative to single-material NMC; they improved both
quantities relative to selected reversed bilayers and blends,
and to single-material LFP. The higher capacity relative to the reverse orientation can be attributed in part to the more conductive electrolyte pathway provided by the separator-facing NMC layer, which reduced time-averaged electrolyte ohmic and concentration overpotentials. Architecture, blend formulation and bilayer NMC thickness fraction should
be selected jointly for the intended charge rate and areal loading. With
appropriate parameterisation and validation, this approach can guide
cathode selection for other material pairs by assessing capacity and
plating margin together.

\end{abstract}

\noindent\textbf{Keywords:} bilayer cathode; blended cathode; Doyle--Fuller--Newman model; fast charging; lithium plating; PyBaMM; NMC; LFP

\section{Introduction}
Fast-charging performance in lithium-ion (Li-ion) batteries can be limited by electrolyte transport, lithium diffusion within active-material particles, electronic resistance and interfacial reaction kinetics. The resulting polarisation can promote side reactions and degradation. For example,
increasing cathode areal loading or charging current density can
intensify through-thickness concentration gradients, active-material
utilisation heterogeneity and local reaction overpotentials. These
limitations are not confined to the positive electrode because the
positive and negative electrodes are coupled through lithium
conservation, electrolyte transport, potential fields, the applied
current and the terminal-voltage constraint. Positive electrode architecture will
therefore alter the electrochemical conditions experienced by the
negative electrode. A negative local interfacial potential difference,
$\phi_{s,n}-\phi_e<0$, indicates a thermodynamic tendency for lithium
deposition \cite{Hein2016Plating}. Here, $\phi_{s,n}$ and $\phi_e$ denote the negative-electrode
solid-phase potential and electrolyte potential, respectively. This motivates jointly assessing delivered areal capacity
and the negative-electrode plating margin when comparing
the effectiveness of cathode architectures.

Conventional cathodes usually have a statistically homogeneous distribution of active material, conductive additive and binder, with electrolyte-filled pore space. This random mixture is convenient and robust, but it does not account for local operating conditions that vary strongly through the electrode thickness during high current density operation. Structured cathodes---including graded, bilayer and multilayer designs---seek to deliberately vary material properties such as active-material identity, particle size, porosity, tortuosity or electronic conductivity with position in the electrode. The design space is consequently very large: even a two-layer cathode with two active materials requires choices of bilayer orientation, layer thickness ratio, porosity, active-material fraction, particle size, tortuosity and operating protocol. Exhaustive experimental exploration is therefore impractical.

Modelling provides a practical means of exploring the large cathode design space. We implemented the full-cell calculations in PyBaMM, which separates the electrochemical model, material parameters, geometry, discretisation and numerical solution within a modular battery-modelling framework \cite{Sulzer2021}. This allowed the same capacity-matching and analysis procedures to be applied across sweeps over cathode architecture, the blended-cathode NMC interpolation parameter, the bilayer NMC thickness fraction, charge rate and loading. We report discrete design-space screening but automated optimisation through tools such as PyBOP is a possible subsequent extension \cite{Planden2025PyBOP}. 

Throughout this paper, NMC denotes lithium nickel manganese cobalt
oxide with composition $\mathrm{Li[Ni_{0.6}Mn_{0.2}Co_{0.2}]O_2}$ (NMC622) and LFP denotes lithium iron phosphate, $\mathrm{LiFePO_4}$. The present work builds on the multilayer Doyle--Fuller--Newman (M-DFN) framework of
Tredenick et al.~\cite{Tredenick2024}, which was validated against
NMC/LFP cathode half-cell measurements and used to explain differences only
between cathode arrangements and to explore bilayer thickness ratios.
Here, the additional graphite negative electrode enables assessment
of the coupled full-cell capacity vs plating margin response, which is of more technological and practical interest in full cells.

The engineering relevance of cathode structuring is illustrated by a
related NMC/lithium manganese iron phosphate (LMFP) system developed at
Taiwan's Industrial Technology Research Institute (ITRI). A patent by
Chang et al.~\cite{Chang2022ITRIPatent}, granted in 2022 and assigned to ITRI, describes simultaneous
slot-die coating of NMC and LMFP slurries to form a bilayer cathode with
LMFP adjacent to the aluminium current collector and NMC adjacent to the
separator. For an 80:20 NMC:LMFP active-material mass ratio in graphite
pouch cells, this orientation retained 85.5\% of the 0.1C capacity at
5C discharge following 0.5C charge, compared with 73.6\% for the reverse
bilayer and 73.4\% for the blended cathode.In February 2023, ITRI signed a collaboration agreement with HCM
Co., Ltd. (HCM), a Taiwanese manufacturer of LMFP cathode materials
and processing equipment. The announced agreement provided for the
transfer of ITRI's LMFP battery technology to HCM and the establishment
of a battery manufacturing pilot line at the company
\cite{HCMITRI2023}. A BMW patent application also describes a bilayer comprising lithium cobalt oxide ($\mathrm{LiCoO_2}$) and LFP, with $\mathrm{LiCoO_2}$ adjacent to the aluminium current collector and LFP in the separator-facing layer
\cite{Maglia2016BMWCompositeElectrode}. These developments support the practical
manufacturing relevance of cathode structuring. 

For the distinct
NMC622/LFP material pairing considered here, the present study provides
a complementary quantitative analysis of reaction, particle
concentration, electrolyte ohmic and electrolyte concentration
overpotentials during fast charge, and relates cathode architecture
to full-cell capacity vs plating margin. Alongside this mechanistic analysis, systematic exploration of the
cathode design space provides a framework for comparing
capacity-matched single-material, blended and bilayer cathodes
under specified operating conditions and selecting candidates
for experimental investigation. We extend the
earlier M-DFN analysis in four ways. First, we formulate the problem at full-cell level with a graphite negative electrode, rather than considering only positive-electrode dynamics. This extension is essential because the two electrodes are coupled during operation: changing the positive-electrode reaction distribution changes the electrolyte concentration field, electrolyte potential, terminal-voltage evolution and lithium-ion flux arriving at the negative electrode. The cathode therefore cannot be optimised in isolation when the design criterion includes a negative-electrode constraint such as avoiding lithium plating. Second, we pose cathode structuring as a capacity vs plating margin design problem in which delivered areal capacity and negative-electrode plating tendency are evaluated simultaneously. Third, we compare bilayer cathodes systematically against capacity-matched single-material and blended NMC/LFP electrodes over variations in C-rate, the blended-cathode NMC interpolation parameter, the bilayer NMC thickness fraction, bilayer orientation and theoretical positive-electrode areal capacity. Fourth, we implement the full-cell M-DFN framework through a parameterised PyBaMM workflow that can be reused for architecture sweeps and NMC-thickness-fraction sweeps. This workflow can be used for future optimisation through PyBOP or related algorithms \cite{Planden2025PyBOP}. The key hypothesis is that structured cathodes can do more than improve positive-electrode utilisation: by altering the coupled full-cell transport, reaction and potential fields, they can also change lithium-plating tendency at the negative electrode during fast charge.

The paper is organised as follows. Section~\ref{sec:methods} describes the full-cell M-DFN model, the PyBaMM-based computational workflow, the capacity-matching procedure, the design variables and the lithium-plating-tendency metric. Section~\ref{sec:results} first introduces the capacity-matched loading scenarios, then compares single-material, blended and bilayer cathodes in terms of high-rate capacity, negative-electrode interfacial-potential evolution, capacity vs plating margin design maps, internal overpotential mechanisms and areal-loading dependence. Section~\ref{sec:discussion} discusses cathode selection for a specified plating
margin, implications for blended- and bilayer-cathode design
and manufacturing, and the limitations of the present model
and priorities for experimental validation and further model
development.

\section{Methods}\label{sec:methods}

\subsection{Model framework}\label{sec:model_framework}
The simulations used a Doyle--Fuller--Newman porous-electrode framework \cite{NewmanTiedemann1975,Doyle1993,Fuller1994} implemented in PyBaMM \cite{Sulzer2021}. The positive electrode contained either one
active material or two particle populations representing NMC and LFP.
In bilayer cathodes, the populations occupied distinct through-thickness regions; in blended cathodes, both particle populations were distributed uniformly throughout the positive electrode. The through-thickness model extension is referred to as
the multilayer DFN (M-DFN) framework. A graphite negative electrode
was included using the negative-electrode parameterisation from
\texttt{Mohtat2020} \cite{Mohtat2020}. The NMC/LFP parameterisation was based on the experimental and modelling study of Tredenick et al.~\cite{Tredenick2024}, which combined measured electrode properties and open-circuit-potential (OCP) data with literature values and parameters fitted to half-cell charge data.

All cell models included a lumped contact resistance of
$9.75~\Omega$. The generic multiphase
composite-electrode formulation followed Ai et al.~\cite{ai2022composite}. The positive-electrode open-circuit-potential functions used the fits in the accompanying MATLAB implementation of Tredenick et al.~\cite{Tredenick2024}, with the implemented expressions and numerical safeguards specified with Supplementary Table S1. The lower and upper cell-voltage cut-offs were \SI{2.1}{V} and
\SI{4.2}{V}, respectively. The initial stoichiometry windows were computed from the full-cell open-circuit-voltage (OCV) map, constructed from the positive- and negative-electrode open-circuit-potential (OCP) functions, using the graphite stoichiometry at the start of charge, $\theta_n^{\mathrm{discharged}}=0.002$, and the start-of-discharge graphite stoichiometry, $\theta_n^{\mathrm{charged}}=0.833$. The resulting active positive-electrode stoichiometry endpoints are
\begin{align*}
  \theta_{p,\mathrm{NMC}}^{\mathrm{charged}} &= 0.2497, & \theta_{p,\mathrm{NMC}}^{\mathrm{discharged}} &= 0.9214,\\
  \theta_{p,\mathrm{LFP}}^{\mathrm{charged}} &= 0.0011, & \theta_{p,\mathrm{LFP}}^{\mathrm{discharged}} &= 0.9979.
\end{align*}

These endpoints define the usable stoichiometry windows used in both
the capacity calculation and the simulation initialisation. Hence, the corresponding stoichiometry windows are $\Delta\theta_{p,\mathrm{NMC}}=0.6717$ and $\Delta\theta_{p,\mathrm{LFP}}=0.9968$.

\subsection{Cathode architectures and notation}
\label{sec:architectures}

\begin{figure}[!htbp]
  \centering
  \maybegraphics[width=0.78\linewidth]{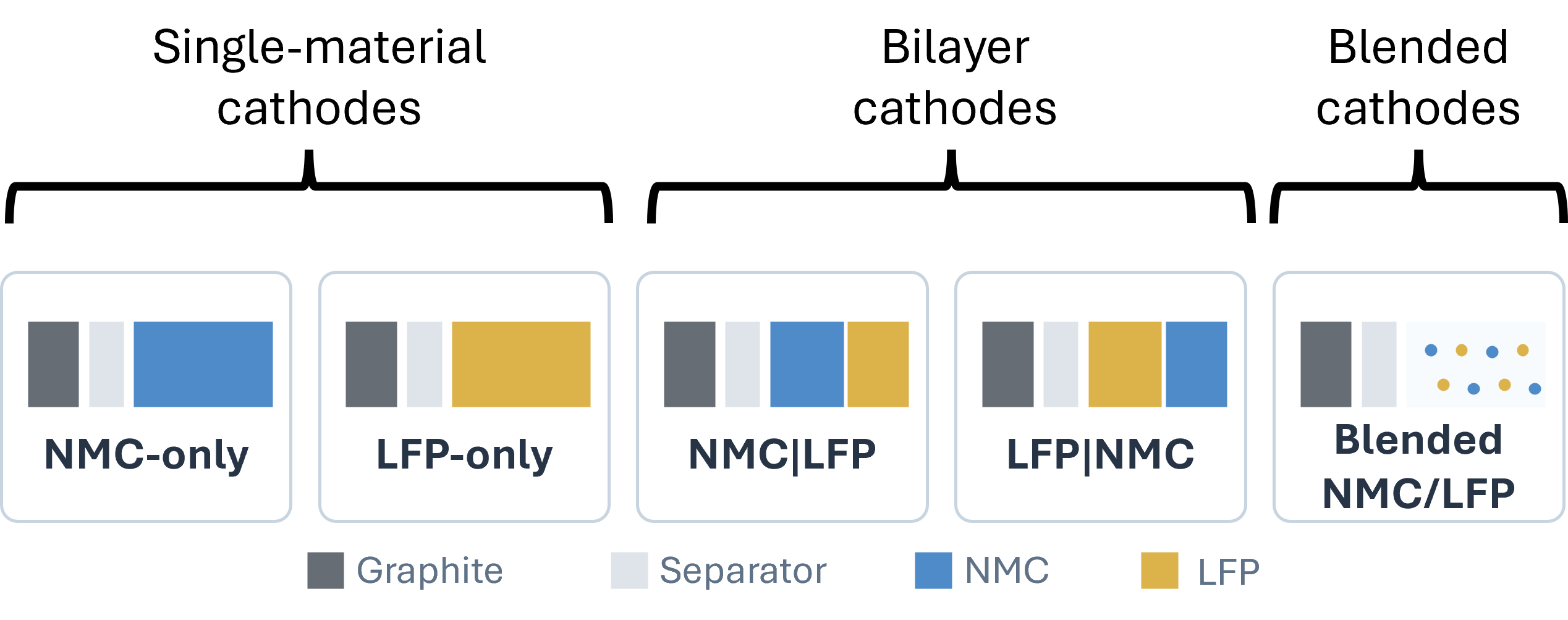}
  \caption{Schematic of the three cathode architecture families considered in this work: single-material cathodes (NMC-only and LFP-only), bilayer cathodes (NMC|LFP and LFP|NMC), and blended NMC/LFP cathodes. Materials in the bilayer notation are listed from the separator towards the positive-electrode current collector. It is to be noted that schematic electrode thickness do not relate to actual thickness and are for illustration purpose only.}
  \label{fig:arch_fam}
\end{figure}

The cathode design space contains three architecture families (single-material, bilayer and blended cathodes), shown schematically in  Figure~\ref{fig:arch_fam} and described below.

\begin{enumerate}
    \item \textbf{Single-material cathodes:} capacity-matched NMC-only
    and LFP-only positive electrodes.

    \item \textbf{Bilayer cathodes:} NMC and LFP occupy two distinct
    through-thickness regions. In the bilayer notation, the materials
are listed from the separator towards the positive current collector.
Thus, NMC$|$LFP denotes NMC adjacent to the separator and LFP
adjacent to the positive current collector, whereas LFP$|$NMC
denotes the reverse orientation. The NMC and LFP layer thicknesses
are denoted by $L_{p,\mathrm{NMC}}$ and $L_{p,\mathrm{LFP}}$,
respectively.

    \item \textbf{Blended cathodes:} NMC and LFP active particles are homogeneously
    distributed throughout the same positive-electrode region. These have been represented as blended NMC/LFP in this paper. The blended-cathode NMC interpolation parameter,
$\omega_{\mathrm{NMC}}\in[0,1]$, interpolates between the
single-material reference-electrode formulations. The complementary parameter is
    $\omega_{\mathrm{LFP}}=1-\omega_{\mathrm{NMC}}$.

\end{enumerate}
For blended cathodes, the sampled interpolation parameters were
$\omega_{\mathrm{NMC}}=0.25,\ 0.50,\ 0.75$.
For bilayers, the NMC thickness fraction is a geometric design variable, as defined below.

For a bilayer cathode, the total positive-electrode thickness is
\[
    L_p
    =
    L_{p,\mathrm{NMC}}+L_{p,\mathrm{LFP}}.
\]
The corresponding layer-thickness fractions are
\[
    f_{\mathrm{NMC}}
    =
    \frac{L_{p,\mathrm{NMC}}}{L_p},
    \qquad
    f_{\mathrm{LFP}}
    =
    \frac{L_{p,\mathrm{LFP}}}{L_p}
    =
    1-f_{\mathrm{NMC}}.
\]

The five representative cathode architectures used in the detailed
comparisons are NMC-only, LFP-only, the NMC$|$LFP and LFP$|$NMC
bilayers with $f_{\mathrm{NMC}}=0.50$, and the blended NMC/LFP
cathode with $\omega_{\mathrm{NMC}}=0.50$.

\begin{figure}[!htbp]
  \centering
  \maybegraphics[width=0.78\linewidth]{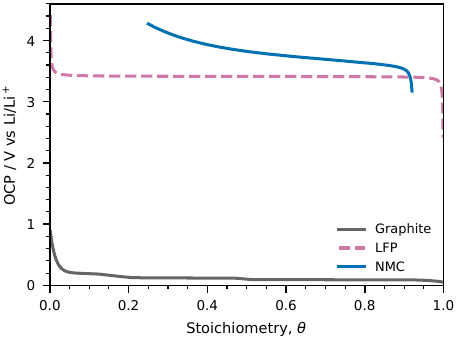}
  \caption{Material open-circuit-potential functions used in the model.
The graphite function follows the \texttt{Mohtat2020}
parameterisation \cite{Mohtat2020}; the NMC and LFP functions follow
the parameterisation of Tredenick et al.~\cite{Tredenick2024}.}
  \label{fig:ocp}
\end{figure}

Across these architectures, the material-specific OCP functions for NMC, LFP and graphite remain unchanged, as shown in Figure~\ref{fig:ocp}. 

\subsection{Capacity matching and N:P ratio}
To compare architectures fairly, candidates are matched by theoretical positive-electrode areal capacity rather than by identical total thickness. For a positive electrode with $N_m$ active-material contributions, the theoretical positive-electrode areal capacity is computed as
\begin{equation}
  Q_p^{\mathrm{th}} = \frac{F}{3600}\frac{1000}{10^4}
  \sum_{i=1}^{N_m} \varepsilon_{s,p,i} L_{p,i} c^{\max}_{s,p,i}\Delta\theta_{p,i},
  \label{eq:Qp_th}
\end{equation}
where $F$ is Faraday's constant,
$\varepsilon_{s,p,i}$ is the active-material volume fraction associated
with contribution $i$, $L_{p,i}$ is the thickness of the
positive-electrode region occupied by that contribution,
$c_{s,p,i}^{\max}$ is the maximum solid lithium concentration, and
$\Delta\theta_{p,i}$ is the usable stoichiometry window of material $i$.
For a blended cathode, the NMC and LFP contributions both occupy the
full positive-electrode thickness, $L_p$, and their phase-specific
active-material volume fractions are calculated from the interpolation
rule in Section~\ref{sec:electrolyte_transport}. The total blended-cathode
thickness is then adjusted to preserve the target theoretical
positive-electrode areal capacity. The factor $1000/10^4$ converts \si{Ah.m^{-2}} to \si{\mAhcmsq}.

For the low-loading scenario defined in
Table~\ref{tab:scenarios}, the NMC$|$LFP bilayer with
$f_{\mathrm{NMC}}=0.50$ had a total positive-electrode thickness of
\SI{88}{\micro\metre}, comprising \SI{44}{\micro\metre} of each
material. Matching the same theoretical positive-electrode areal
capacity required a thickness of
\SI{77.08}{\micro\metre} for the NMC-only cathode and
\SI{102.52}{\micro\metre} for the LFP-only cathode. 

The negative-electrode thickness was adjusted to maintain a target
theoretical negative-to-positive capacity ratio,
$\mathrm{N:P}=Q_n^{\mathrm{th}}/Q_p^{\mathrm{th}}$, of
1.15. Thus, the negative electrode had 15\% more
theoretical capacity than the positive electrode. This fixed capacity
balance was a comparison constraint, not an optimised design result;
the positive electrode set the theoretical capacity used to define
the C-rate.
The loading scenarios and their capacity-matched thicknesses are
listed in Table~\ref{tab:scenarios}; the detailed reference values are
reported in Supplementary Table~S2.

\subsection{Charge protocol and capacity metric}
The main architecture comparisons used separate constant-current charging simulations at 0.1C, 1C and 2.5C for each loading scenario in Table~\ref{tab:scenarios}. Each simulation started from the discharged stoichiometries specified in Section~\ref{sec:model_framework} and ended when the terminal cell voltage reached \SI{4.2}{\volt}.

At a theoretical positive-electrode areal capacity of \SI{3.92}{\mAhcmsq}, corresponding to the low loading scenario, we also compared NMC|LFP bilayers over a wider set of NMC thickness fractions at 2.5C and 3.5C. For each fraction, the total cathode thickness was adjusted to preserve the same theoretical areal capacity. We then identified the NMC thickness fraction giving the highest delivered areal capacity among the bilayers evaluated at each charge rate.
For each loading scenario, the matched theoretical positive-electrode
areal capacity defined the 1C current:
\[
I_{1\mathrm{C}}\;[\mathrm{A}]
=\frac{
Q_p^{\mathrm{th}}\;[\mathrm{mA\,h\,cm^{-2}}]
\,A_{\mathrm{elec}}\;[\mathrm{cm^2}]
}{1000\times 1\;[\mathrm{h}]}.
\]
Thus, all architectures within a loading scenario used the same
applied current at a given C-rate. Writing $C$ for the numerical
C-rate, so that $C=2.5$ denotes 2.5C charge, the applied current
magnitude was $|I|=C I_{1\mathrm{C}}$ and its areal density was
$|I|/A_{\mathrm{elec}}$. The theoretical capacity defines
the current reference; the delivered areal capacity measures the
charge passed before voltage termination and need not equal that
reference at finite rate. The delivered areal capacity is computed from the simulated current and termination time:
\begin{equation}
Q_{\mathrm{del}}
=
\frac{1000}{3600A_{\mathrm{elec}}}
\int_0^{t_{\mathrm{end}}}|I(t)|\,\mathrm{d}t,
\label{eq:delivered_capacity}
\end{equation}
where $|I(t)|$ is the magnitude of the applied current in A,
$t_{\mathrm{end}}$ is the voltage-cut-off time in s, and
$A_{\mathrm{elec}}$ is the electrode area in cm$^2$. Under the
galvanostatic protocols used here, Eq.~\eqref{eq:delivered_capacity}
reduces to
$Q_{\mathrm{del}}=1000|I|t_{\mathrm{end}}/
(3600A_{\mathrm{elec}})$. 

\subsection{Architecture-dependent electrolyte transport}
\label{sec:electrolyte_transport}

The DFN equations and their derivation are described in detail by Brosa Planella et al.~\cite{BrosaPlanella2022}. Here we summarise the electrolyte mass- and charge-conservation equations and specify how porosity and effective electrolyte transport coefficients were assigned in single-material, bilayer and blended cathodes. The through-cell coordinate $x$ increases from the negative current collector at $x=0$ to the positive current collector at $x=L_n+L_s+L_p$, where $L_n$, $L_s$ and $L_p$ are the negative-electrode, separator and positive-electrode thicknesses, respectively. The negative-electrode--separator interface is at $x=L_n$. In each cell region
$k\in\{n,s,p\}$, corresponding to the negative electrode, separator
and positive electrode, respectively,
\begin{equation}
    \varepsilon_{e,k}
    \frac{\partial c_{e,k}}{\partial t}
    =
    -\frac{\partial N_{e,k}}{\partial x}
    +
    \frac{1}{F}
    \frac{\partial i_{e,k}}{\partial x},
\end{equation}
where $\varepsilon_{\mathrm{e},k}$ is the porosity of region $k$,
defined as the electrolyte-filled pore volume divided by the
total region volume, $c_{\mathrm{e},k}$ is the electrolyte
concentration per unit pore volume, $N_{\mathrm{e},k}$ is the
lithium-ion molar flux, and $i_{\mathrm{e},k}$ is the electrolyte
current density. Both flux and current density are defined
per unit total cross-sectional area. The constitutive relations are
\begin{equation}
    N_{e,k}
    =
    -D_{e,k}^{\mathrm{eff}}
    \frac{\partial c_{e,k}}{\partial x}
    +
    \frac{t_+^0}{F}i_{e,k},
\end{equation}
and
\begin{equation}
    i_{e,k}
    =
    \kappa_{e,k}^{\mathrm{eff}}
    \left[
        -\frac{\partial\phi_{e,k}}{\partial x}
        +
        \frac{2RT}{F}
        (1-t_+^0)\chi
        \frac{\partial\ln c_{e,k}}{\partial x}
    \right],
\end{equation}
where $D_e$ and $\kappa_e$ are the bulk electrolyte diffusivity and
conductivity, $t_+^0$ is the cation transference number relative to the solvent, and $\chi$ is
the thermodynamic factor. Here, $R$ is the gas constant and $T$ is the absolute temperature. All simulations were isothermal at \SI{293.15}{K}, with
$t_+^0=0.37$ and $\chi=1$.

The effective electrolyte transport coefficients are written as
\begin{equation}
    D_{e,k}^{\mathrm{eff}}
    =
    B_{e,k}D_e(c_{e,k}),
    \qquad
    \kappa_{e,k}^{\mathrm{eff}}
    =
    B_{e,k}\kappa_e(c_{e,k}),
\end{equation}
where $B_{e,k}$ is the electrolyte transport efficiency, written in
terms of the porosity and tortuosity factor as
\begin{equation}
    B_{e,k}(x)
    =
    \frac{\varepsilon_{e,k}(x)}
         {\tau_{e,k}(x)}.
    \label{eq:transport_efficiency}
\end{equation}

Here, $\tau_{\mathrm{e},k}$ is the electrolyte tortuosity factor.
It is calculated from the local porosity and Bruggeman exponent $b_k$, rather than determined from a
microstructure-resolved calculation:
\begin{equation}
    \tau_{e,k}
    =
    \varepsilon_{e,k}^{\,1-b_k},
\end{equation}
so that
\begin{equation}
    B_{e,k}
    =
    \frac{\varepsilon_{e,k}}
         {\varepsilon_{e,k}^{\,1-b_k}}
    =
    \varepsilon_{e,k}^{\,b_k}.
\end{equation}
This recovers the local Bruggeman relation for electrolyte transport efficiency. The negative-electrode
and separator transport efficiencies are spatially uniform, whereas
the positive-electrode transport efficiency is assigned according to
cathode architecture. For bilayer cathodes, this retains the distinct
NMC and LFP transport efficiencies rather than replacing them with a
single positive-electrode-averaged value.

The porosities of the NMC and LFP layers are denoted by
$\varepsilon_{\mathrm{e,NMC}}$ and
$\varepsilon_{\mathrm{e,LFP}}$, respectively.
For an NMC$|$LFP bilayer, the positive-electrode tortuosity
factor is
\begin{equation}
    \tau_{e,p}(x)
    =
    \begin{cases}
        \varepsilon_{e,\mathrm{NMC}}^{
            1-b_{\mathrm{NMC}}},
        &
        x_{sp}\leq x<x_{\mathrm{int}},
        \\[1mm]
        \varepsilon_{e,\mathrm{LFP}}^{
            1-b_{\mathrm{LFP}}},
        &
        x_{\mathrm{int}}\leq x\leq x_{pc},
    \end{cases}
\end{equation}
where $x_{sp}$ is the separator--positive-electrode interface,
$x_{pc}$ is the positive-electrode--current-collector interface, and
$x_{\mathrm{int}}$ is the internal bilayer interface. For an NMC$|$LFP cathode,
$x_{\mathrm{int}}=x_{\mathrm{sp}}+f_{\mathrm{NMC}}L_p$.
For an LFP$|$NMC cathode, the material assignments are reversed
and $x_{\mathrm{int}}=x_{\mathrm{sp}}+
(1-f_{\mathrm{NMC}})L_p$. No separate electrolyte-transport resistance is imposed at the
internal bilayer interface; the interface is represented solely through
the piecewise change in local porosity and transport efficiency. The values used
here are
$b_{\mathrm{NMC}}=1.6$,
$b_{\mathrm{LFP}}=2.1$ and
$b_s=1.5$, with positive-electrode porosities of
$0.31$ for NMC and $0.26$ for LFP and a separator porosity of
$0.45$.

For blended cathodes, NMC and LFP are represented as two
active-material particle populations throughout the same
positive-electrode region. The populations retain separate
particle-diffusion, open-circuit-potential and kinetic relations, while
sharing the positive-electrode solid potential and electrolyte fields.
This multiphase electrochemical formulation follows the general
composite-electrode model of Ai et al.~\cite{ai2022composite}. The blended-cathode formulation is parameterised by the blended-cathode NMC interpolation parameter $\omega_{\mathrm{NMC}}$. The phase-specific
active-material volume fractions are
\[
    \varepsilon_{s,\mathrm{NMC}}^{\mathrm{blend}}
    =
    \omega_{\mathrm{NMC}}
    \varepsilon_{s,\mathrm{NMC}}^{\mathrm{ref}},
    \qquad
    \varepsilon_{s,\mathrm{LFP}}^{\mathrm{blend}}
    =
    \omega_{\mathrm{LFP}}
    \varepsilon_{s,\mathrm{LFP}}^{\mathrm{ref}},
\]
where the superscript $\mathrm{ref}$ denotes the corresponding
single-material reference-electrode value. 

Consequently, the NMC share of the total blended active-material
volume is
\begin{equation}
\chi_{\mathrm{NMC}}^{\mathrm{AM}}=
\frac{\omega_{\mathrm{NMC}}
      \varepsilon_{s,\mathrm{NMC}}^{\mathrm{ref}}}
     {\omega_{\mathrm{NMC}}
      \varepsilon_{s,\mathrm{NMC}}^{\mathrm{ref}}
      +(1-\omega_{\mathrm{NMC}})
      \varepsilon_{s,\mathrm{LFP}}^{\mathrm{ref}}}.
\label{eq:true_am_fraction}
\end{equation}
With the reference volume fractions used here,
$\omega_{\mathrm{NMC}}=0.50$ gives
$\chi_{\mathrm{NMC}}^{\mathrm{AM}}=0.4803$.

The blended-cathode porosity is interpolated according to
\[
    \varepsilon_{e,\mathrm{blend}}
    =
    \omega_{\mathrm{NMC}}
    \varepsilon_{e,\mathrm{NMC}}^{\mathrm{ref}}
    +
    \omega_{\mathrm{LFP}}
    \varepsilon_{e,\mathrm{LFP}}^{\mathrm{ref}}.
\]

Here, $\varepsilon_{\mathrm{e,blend}}$ is the blended-cathode
porosity, while $\varepsilon_{\mathrm{e,NMC}}^{\mathrm{ref}}$
and $\varepsilon_{\mathrm{e,LFP}}^{\mathrm{ref}}$ are the
porosities of the corresponding single-material reference
electrodes.

This linear interpolation is one possible approach to specifying
blended-cathode porosity. Both single-material reference electrodes have an inactive-solid
volume fraction of 0.11. Interpolating their active-material
fractions and porosities with the same weights preserves this
fraction in every blended cathode, but does not account for
changes in particle packing or porosity caused by manufacturing
and compaction. Alternatives include using the
measured final porosity of each blend or an experimentally calibrated
compaction relation accounting for formulation and processing
conditions. For example, Jobst et al.~\cite{Jobst2020Blend} prepared
ternary cathode blends with a common target porosity of 30\%, while
Primo et al.~\cite{Primo2021Calendering} fitted porosity--pressure
compaction curves for NMC cathodes with different active-material,
carbon and binder formulations using an empirical Heckel-type
relation. Neither study validates a porosity mixing law for NMC/LFP blends.

A pore-volume-weighted effective Bruggeman exponent is then calculated
as
\[
    b_{\mathrm{blend}}
    =
    \frac{
        \omega_{\mathrm{NMC}}
        \varepsilon_{e,\mathrm{NMC}}^{\mathrm{ref}}
        b_{\mathrm{NMC}}
        +
        \omega_{\mathrm{LFP}}
        \varepsilon_{e,\mathrm{LFP}}^{\mathrm{ref}}
        b_{\mathrm{LFP}}
    }{
        \varepsilon_{e,\mathrm{blend}}
    }.
\]
The corresponding tortuosity factor and electrolyte transport
efficiency are
\[
    \tau_{e,\mathrm{blend}}
    =
    \varepsilon_{e,\mathrm{blend}}^{
        1-b_{\mathrm{blend}}
    },
    \qquad
    B_{e,\mathrm{blend}}
    =
    \frac{\varepsilon_{e,\mathrm{blend}}}
         {\tau_{e,\mathrm{blend}}}
    =
    \varepsilon_{e,\mathrm{blend}}^{
        b_{\mathrm{blend}}
    }.
\]
For a given interpolation parameter, the porosity, Bruggeman
exponent, electrolyte tortuosity factor and electrolyte transport
efficiency are spatially uniform through the blended-cathode
thickness, but vary between blended compositions. The porosity interpolation and pore-volume-weighted Bruggeman exponent
are modelling assumptions of this work. They provide a
Bruggeman-equivalent representation of electrolyte transport
efficiency, not a microstructure-resolved prediction or a validated
blend-packing law.

The bulk electrolyte diffusivity and conductivity are represented by
concentration-dependent fitted functions. To prevent non-physical
negative values outside the principal fitting interval, both
expressions are smoothly regularised at high concentration and
constrained to remain positive.

\subsection{Lithium-plating tendency metric}
Alongside delivered areal capacity, we assess lithium-plating tendency
using the local negative-electrode interfacial potential difference
relative to Li/Li$^+$,

\begin{equation}
    \Delta\phi_n(x,t)
    =
    \phi_{s,n}(x,t)-\phi_e(x,t),
    \qquad
    0\leq x\leq L_n,
\end{equation}
Here $0\leq x\leq L_n$ spans the negative electrode, using the through-cell coordinate defined in Section~\ref{sec:electrolyte_transport}.

The model does not include lithium-plating or stripping kinetics. We therefore assess thermodynamic plating tendency using the plating margin, defined as the minimum local negative-electrode interfacial potential difference over the negative-electrode thickness and the charging period:
\begin{equation}
    \Psi
    =
    \min_{\substack{0\leq x\leq L_n\\
                    0\leq t\leq t_{\mathrm{end}}}}
    \Delta\phi_n(x,t).
    \label{eq:plating_metric}
\end{equation}

More positive values of $\Psi$ indicate a larger thermodynamic margin to
lithium plating. A value $\Psi<0$ indicates that the local negative-electrode
interfacial potential difference became negative at some position and time during charge.
It indicates a
thermodynamic tendency for lithium deposition. A numerical evaluation of $\Delta\phi_n(x,t)$ over the
negative-electrode mesh and a finely resolved time grid showed that,
for all representative cathode architectures examined at 2.5C, its
minimum occurred at the negative-electrode--separator interface,
$x=L_n$. The time-dependent interfacial potential difference at the negative-electrode--separator interface is denoted by $\psi_n^{\mathrm{sep}}(t)$:
\begin{equation}
    \psi_n^{\mathrm{sep}}(t)
    =
    \Delta\phi_n(L_n,t)
    =
    \phi_{s,n}(L_n,t)-\phi_e(L_n,t).
\end{equation}
When the minimum over position and charging time occurs at this interface, the plating margin can be obtained by minimising this boundary value over time:
\begin{equation}
    \Psi
    =
    \min_{0\leq t\leq t_{\mathrm{end}}}
    \psi_n^{\mathrm{sep}}(t).
\end{equation}

The corresponding constrained design problem can therefore be written as

\begin{align}
  \max_{\boldsymbol{z}} \quad & Q_{\mathrm{del}}(\boldsymbol{z};C,\boldsymbol{\theta}) \\
  \mathrm{subject\ to}\quad & \Psi(\boldsymbol{z};C,\boldsymbol{\theta}) \geq \Psi_{\min},
\end{align}
where $\mathbf{z}$ contains the architecture family, blended-cathode NMC
interpolation parameter $\omega_{\mathrm{NMC}}$, bilayer orientation, bilayer NMC
thickness fraction $f_{\mathrm{NMC}}$, layer thicknesses and any
additional structural variables; $C$ is C-rate; $\boldsymbol{\theta}$ denotes model parameters; and $\Psi_{\min}$ is a prescribed lower bound on the plating-tendency metric. The present study evaluates this design problem using discrete sweeps over cathode architecture, the blended-cathode NMC interpolation parameter, the bilayer NMC thickness fraction and loading, rather than a numerical optimiser. Choosing $\Psi_{\min}=0$ requires the modelled interfacial potential
difference to remain nonnegative throughout charge; a positive bound
adds a prescribed thermodynamic margin. Negative values of $\Psi$
describe thermodynamic plating tendency.

\subsection{Computational implementation and numerical settings}
\label{sec:pybamm_workflow}
The full-cell calculations were performed in a parameterised Python
workflow using PyBaMM version 25.10.2 \cite{Sulzer2021}. For each
sampled architecture, the workflow used the material-specific parameter values,
calculated the electrode thicknesses required for capacity matching,
set the initial stoichiometries and solved the galvanostatic charge
protocol. Delivered areal capacity, concentration and potential fields,
overpotential contributions and the plating-tendency metric were
then extracted from the solutions.

The IDAKLU solver used relative and absolute tolerances of $10^{-6}$
\cite{Hindmarsh2005SUNDIALS}. The standard mesh comprised 61
through-thickness points in the negative electrode, 21 in the separator
and 41 in the positive electrode, with 50 radial points in the negative
particles and 60 in each positive particle. The positive-electrode mesh used 80--200 points in the bilayer NMC thickness-fraction sweeps. The material, transport, operating and numerical parameters
are listed in Supplementary Tables~S1--S4.

\section{Results}\label{sec:results}

\subsection{Capacity-matched loading scenarios}
\label{sec:capacity_matched_scenarios}

Table~\ref{tab:scenarios} summarises the three capacity-matched loading
scenarios. Architectures were compared at the same theoretical
positive-electrode areal capacity and target N:P ratio within each
scenario. The low-loading scenario was used for the detailed
architecture comparisons; the medium- and high-loading scenarios
tested how those comparisons changed with loading.

\begin{table}[t]
\centering
\caption{Capacity-matched full-cell loading scenarios with a target N:P ratio of 1.15. The listed $L_p$ values are the positive-electrode thicknesses of the NMC-only reference cathodes. Other cathode architectures have different positive-electrode thicknesses to preserve the same $Q_p^{\mathrm{th}}$. Within each scenario, $L_n$ and $Q_p^{\mathrm{th}}$ apply to all architectures.}
\label{tab:scenarios}
\begin{tabular}{lccc}

\hline
Scenario & $L_p$ [$\mu\mathrm{m}$] & $L_n$ [$\mu\mathrm{m}$]
& $Q_p^{\mathrm{th}}$ [$\mathrm{mA\,h\,cm^{-2}}$] \\
\hline
Low loading    & 77.1 & 115.5 & 3.92 \\
Medium loading & 100  & 149.8 & 5.08 \\
High loading   & 115  & 172.3 & 5.85 \\
\hline
\end{tabular}
\end{table}

\subsection{Rate-dependent delivered areal capacity}\label{sec:rate_capacity}

\begin{figure}[!htbp]
  \centering
  \maybegraphics[width=0.82\linewidth]{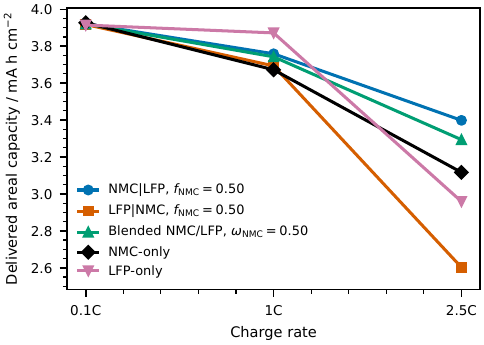}
  \caption{Delivered areal capacity as a function of charge rate for
representative capacity-matched cathodes in the low-loading scenario.
Both bilayer orientations use $f_{\mathrm{NMC}}=0.50$, and the blended
cathode uses $\omega_{\mathrm{NMC}}=0.50$.}
  \label{fig:capacity_rate}
\end{figure}

At 0.1C, all the cathode architectures delivered nearly the same areal
capacity, consistent with relatively small and similar transport and kinetic polarisation.
Capacity differences became appreciable at 1C and pronounced at 2.5C. Table~\ref{tab:capacity_low} summarises selected low-loading
configurations, while Figure~\ref{fig:capacity_rate} compares the
representative bilayers with $f_{\mathrm{NMC}}=0.50$ and the blended
cathode with $\omega_{\mathrm{NMC}}=0.50$ against the single-material
cathodes. At 2.5C, the highest-capacity architecture among the configurations listed in Table~\ref{tab:capacity_low} is the NMC$|$LFP bilayer with $f_{\mathrm{NMC}}=0.25$, which delivers \SI{3.56}{\mAhcmsq}. This corresponds to 90.8\% of the theoretical positive-electrode areal capacity, compared with 79.5\% for the capacity-matched NMC-only cathode and 75.5\% for the capacity-matched LFP-only cathode. Relative to the NMC-only reference, this NMC$|$LFP bilayer improves the 2.5C delivered areal capacity by 14.2\%; relative to the best blended cathode in the same architecture set, the improvement is 5.0\%.

\begin{table*}[t]
\centering
\small
\setlength{\tabcolsep}{4pt}
\caption{Selected low-loading delivered areal capacities in
\si{\mAhcmsq}, with $Q_p^{\mathrm{th}}=\SI{3.92}{\mAhcmsq}$.
Here, $f_{\mathrm{NMC}}$ is the bilayer NMC thickness fraction and
$\omega_{\mathrm{NMC}}$ the blended-cathode NMC interpolation
parameter. A dash denotes a parameter that does not apply.}
\label{tab:capacity_low}
\begin{tabular}{lcccccc}
\toprule
Architecture & $f_{\mathrm{NMC}}$ & $\omega_{\mathrm{NMC}}$
& $Q_{0.1C}$ & $Q_{1C}$ & $Q_{2.5C}$
& $Q_{2.5C}/Q_p^{\mathrm{th}}$ \\
\midrule
NMC-only        & --   & --   & 3.93 & 3.67 & 3.12 & 0.80 \\
LFP-only        & --   & --   & 3.92 & 3.87 & 2.96 & 0.76 \\
Blended NMC/LFP & --   & 0.25 & 3.92 & 3.79 & 3.39 & 0.86 \\
Blended NMC/LFP & --   & 0.50 & 3.92 & 3.74 & 3.30 & 0.84 \\
Blended NMC/LFP & --   & 0.75 & 3.92 & 3.70 & 3.20 & 0.82 \\
NMC$|$LFP       & 0.05 & --   & 3.92 & 3.85 & 3.12 & 0.80 \\
NMC$|$LFP       & 0.10 & --   & 3.92 & 3.84 & 3.30 & 0.85 \\
NMC$|$LFP       & 0.25 & --   & 3.92 & 3.81 & 3.56 & 0.91 \\
NMC$|$LFP       & 0.50 & --   & 3.92 & 3.76 & 3.40 & 0.87 \\
LFP$|$NMC       & 0.10 & --   & 3.91 & 3.80 & 2.93 & 0.75 \\
LFP$|$NMC       & 0.25 & --   & 3.92 & 3.75 & 2.72 & 0.69 \\
LFP$|$NMC       & 0.50 & --   & 3.92 & 3.69 & 2.60 & 0.66 \\
LFP$|$NMC       & 0.75 & --   & 3.92 & 3.67 & 2.99 & 0.76 \\
\bottomrule
\end{tabular}
\end{table*}

\begin{figure}[!htbp]
  \centering
  \maybegraphics[width=0.82\linewidth]{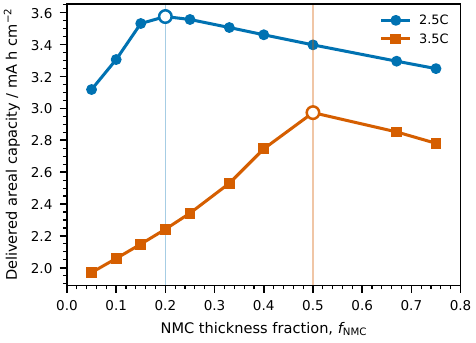}
  \caption{Delivered areal capacity versus NMC thickness
fraction for low-loading NMC$|$LFP bilayers charged at 2.5C and 3.5C.
The maxima of the capacity occur at $f_{\mathrm{NMC}}=0.20$ and
$f_{\mathrm{NMC}}=0.50$, respectively.}
  \label{fig:nmc_sweeps}
\end{figure}

The capacity-maximising NMC thickness fraction depends on
charge rate. Figure~\ref{fig:nmc_sweeps} examines NMC$|$LFP bilayers over a wider set of NMC thickness fractions at 2.5C and 3.5C. At 2.5C, the capacity maximum occured near $f_{\mathrm{NMC}}=0.20$, with $Q_{\mathrm{del}}=\SI{3.58}{\mAhcmsq}$. At 3.5C, the maximum shifted to $f_{\mathrm{NMC}}=0.50$, with $Q_{\mathrm{del}}=\SI{2.97}{\mAhcmsq}$. Selecting a fixed bilayer NMC thickness fraction without considering the
operating condition can miss the highest-capacity design in the
sampled set.

The NMC-thickness-fraction sweeps in Figure~\ref{fig:nmc_sweeps}
show how the bilayer NMC thickness fraction affected high-rate delivered areal
capacity. We next examine whether these design variables also change
the local negative-electrode interfacial potential difference used to
evaluate lithium-plating tendency.

\subsection{Spatial and temporal evolution of the negative-electrode
interfacial potential difference}\label{sec:neg_electrode_potential_evolution}

\begin{figure}[!htbp]
    \centering
    \maybegraphics[width=\linewidth]{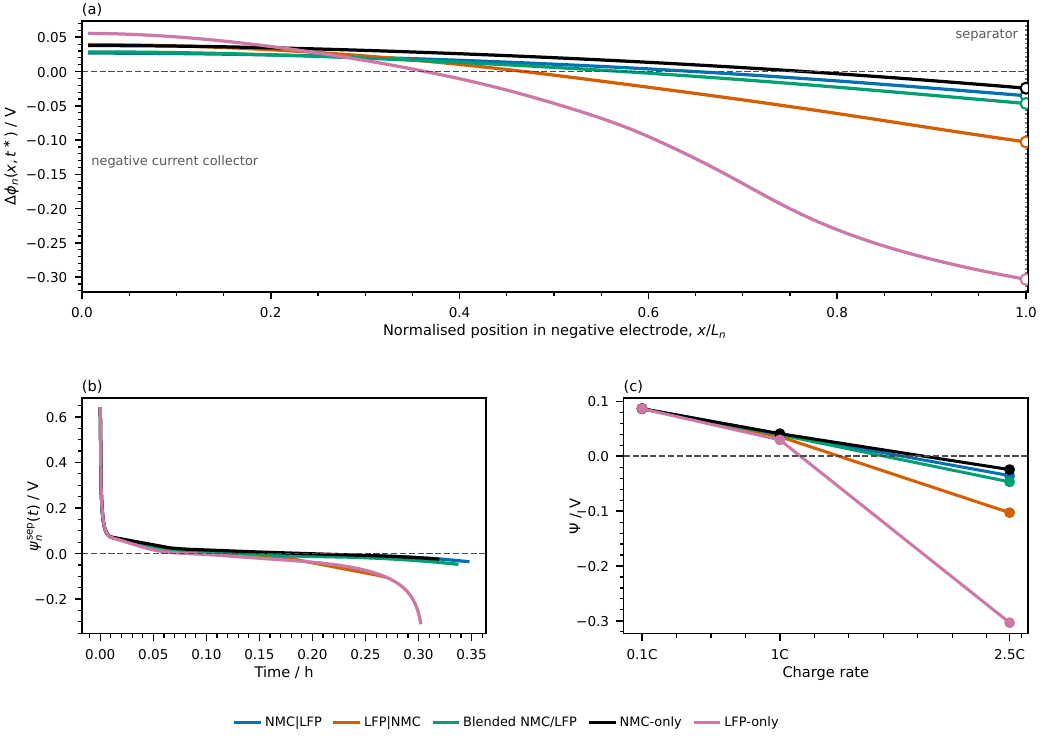}
  
  \caption{Spatial and temporal evolution of the negative-electrode
interfacial potential difference. (a) Profiles across the negative
electrode, evaluated at the time $t^\ast$ at which each representative
architecture reaches its minimum separator-interface value during 2.5C
charge. Open markers identify the spatial minima, which occur at $x=L_n$ in these profiles. (b) Separator-interface trace,
$\psi_n^{\mathrm{sep}}(t)=\Delta\phi_n(L_n,t)$, during 2.5C charge.
(c) Minimum separator-interface value as a function of charge rate.}
  \label{fig:neg_electrode_potential}
\end{figure}

Figure~\ref{fig:neg_electrode_potential} shows how charge rate and
cathode architecture affect the negative-electrode interfacial
potential difference. The comparison uses the same five representative
cathode architectures as Figure~\ref{fig:capacity_rate}: NMC-only,
LFP-only, the two bilayer orientations with
$f_{\mathrm{NMC}}=0.50$, and the blended cathode with
$\omega_{\mathrm{NMC}}=0.50$.

At 2.5C, the spatial profiles in
Figure~\ref{fig:neg_electrode_potential}(a) decreased towards the
separator, where all five profiles reach their minimum values.
$\Delta\phi_n$ remained positive near the
negative current collector but becomes negative near the separator,
showing why its local value matters when assessing lithium-plating
tendency. LFP-only exhibited the largest through-thickness variation.
For each architecture, we first identified the time $t^\ast$ at which the separator-interface potential difference, $\psi_n^{\mathrm{sep}}(t)$, reached its lowest value during the 2.5C charge, as shown in Figure~\ref{fig:neg_electrode_potential}(b). Figure~\ref{fig:neg_electrode_potential}(a) shows the spatial profile at that time. The selected times and corresponding charge progress differ between architectures.

Figure~\ref{fig:neg_electrode_potential}(b) shows how the
separator-interface value, $\psi_n^{\mathrm{sep}}(t)$, evolves during
2.5C charge. The traces initially decrease rapidly and remain close
together, before separating more strongly later in the charge. LFP-only
shows a particularly steep decline towards the end of charge.
The traces also terminate at different times: NMC$|$LFP sustains
charging for longer than LFP$|$NMC, consistent with its higher
delivered areal capacity under the common applied current.

Figure~\ref{fig:neg_electrode_potential}(c) summarises the charge-rate
dependence. At 0.1C and 1C, the separator-interface potential difference remains
positive throughout charge for all five cathode architectures.
At 2.5C, all five minima are negative, with NMC-only retaining the
largest plating margin, $\Psi$, and LFP-only the smallest. At 2.5C, the plating margin for NMC$|$LFP was approximately
\SI{67.4}{mV} higher than that for LFP$|$NMC. These differences arise
despite the common negative-electrode design and capacity balancing.

At 2.5C, all five cathode architectures reach negative interfacial potential differences at the separator, indicating a thermodynamic tendency for lithium deposition. Within this comparison, the cathode architecture with the highest delivered areal capacity need not have the largest plating margin. The next section compares these two quantities across the wider set of cathode architectures using capacity vs plating margin design maps.

\subsection{Capacity vs plating margin design maps}\label{sec:capacity_plating_map}

\begin{figure}[!htbp]
  \centering
  \maybegraphics[width=1.0\linewidth]{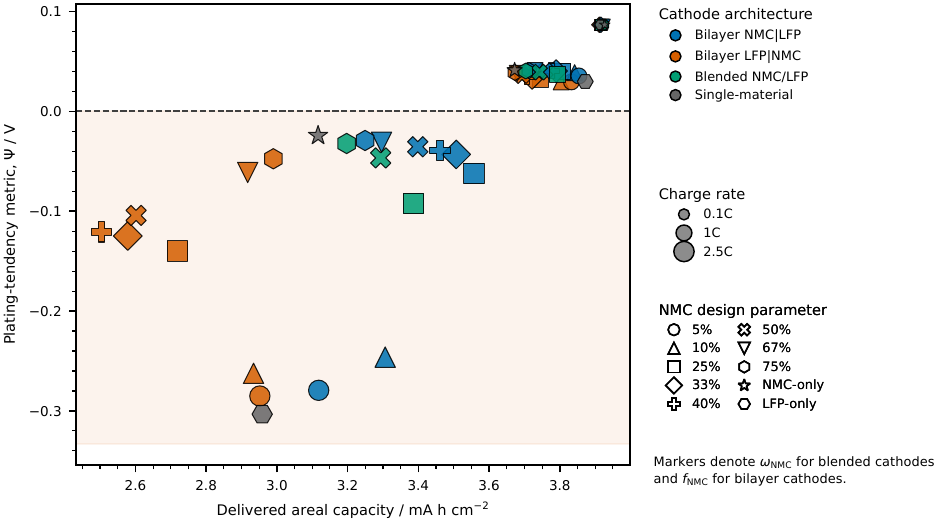}
  \caption{Capacity vs plating-margin design map for the low-loading, capacity-matched architecture sweep. Each point represents one architecture at one C-rate. Colour distinguishes NMC$|$LFP bilayers, LFP$|$NMC bilayers,
blended cathodes and single-material cathodes; marker size denotes charge rate; and marker shape distinguishes the bilayer NMC thickness fraction, the blended-cathode NMC interpolation parameter and the single-material cathodes, as indicated in the legend. The shaded region indicates  $\Psi< 0$, corresponding to
thermodynamic lithium-plating tendency.}
  \label{fig:tradeoff_low}
\end{figure}

Figure~\ref{fig:tradeoff_low} compares delivered areal capacity
and the plating-tendency metric, $\Psi$, across the
low-loading, capacity-matched cathode architectures. The responses were closely grouped at 0.1C but separated substantially at 2.5C, showing differences between single-material, blended and bilayer cathodes, as well as the effects of bilayer orientation, the bilayer NMC thickness fraction and the blended-cathode NMC interpolation parameter.

At 2.5C, NMC-only had the largest plating margin and LFP-only
the smallest, with $\Psi\approx\SI{-24}{mV}$ and
$\Psi\approx\SI{-303}{mV}$, respectively. Several NMC$|$LFP
bilayers and all three blended cathodes nevertheless
delivered higher areal capacity than either single-material
cathode. For example, the NMC$|$LFP bilayer with
$f_{\mathrm{NMC}}=0.50$ delivered
\SI{3.40}{\mAhcmsq}, compared with
\SI{3.12}{\mAhcmsq} for NMC-only. This represented a
9.0\% capacity increase, while its plating margin was \SI{11}{mV} smaller. Thus, this bilayer retained
much of the plating margin of NMC-only while delivering
higher areal capacity.

The reverse bilayer orientation gave a less favourable
comparison. At every corresponding NMC thickness fraction
at 2.5C, NMC$|$LFP provided both higher delivered
areal capacity and a larger plating margin than LFP$|$NMC.
For $f_{\mathrm{NMC}}=0.50$, changing the orientation from
NMC$|$LFP to LFP$|$NMC reduced capacity from
\SI{3.40}{\mAhcmsq} to \SI{2.60}{\mAhcmsq},
while $\Psi$ decreased from approximately
\SI{-36}{mV} to \SI{-104}{mV}. All LFP$|$NMC
bilayers also delivered lower capacity and had smaller
plating margins than NMC-only at this rate. The advantage
of combining NMC and LFP therefore depended strongly on
the bilayer orientation.

For NMC$|$LFP, decreasing the NMC thickness fraction did not
improve performance monotonically. Among the fractions plotted
in Figure~\ref{fig:tradeoff_low}, $f_{\mathrm{NMC}}=0.25$
gave the largest delivered areal capacity,
\SI{3.56}{\mAhcmsq}, with $\Psi\approx\SI{-62}{mV}$.
Increasing $f_{\mathrm{NMC}}$ from 0.25 to 0.75 increased
the plating margin but reduced capacity. Reducing $f_{\mathrm{NMC}}$ from 0.25 to the smaller fractions
in Figure~\ref{fig:tradeoff_low}, 0.10 and 0.05, reduced both quantities.
At $f_{\mathrm{NMC}}=0.10$ and 0.05, capacities fell to \SI{3.31}{\mAhcmsq} and
\SI{3.12}{\mAhcmsq}, while $\Psi$ decreased to \SI{-246}{mV} and \SI{-279}{mV},
respectively. These thin separator-facing NMC layers improved
capacity and plating margin relative to LFP-only, but their
plating margins remained substantially smaller than that of
NMC-only. In particular, the bilayer with
$f_{\mathrm{NMC}}=0.05$ delivered almost the same capacity
as NMC-only while having a much smaller plating margin.

The blended cathodes showed a different dependence over the
sampled range. Decreasing $\omega_{\mathrm{NMC}}$ from
0.75 to 0.25 increased delivered areal capacity from \SI{3.20}{\mAhcmsq} to
\SI{3.39}{\mAhcmsq}, while $\Psi$ decreased from \SI{-32}{mV} to \SI{-92}{mV}.
All three blended cathodes therefore delivered more capacity
than either single-material cathode, with plating margins
between those of NMC-only and LFP-only. However, every
blended cathode was surpassed in both capacity and plating
margin by at least one NMC$|$LFP bilayer architecture.

Under these low-loading, 2.5C conditions, NMC-only provided
the largest plating margin, whereas the NMC$|$LFP bilayer
with $f_{\mathrm{NMC}}=0.25$ provided the largest capacity
among the architectures plotted in
Figure~\ref{fig:tradeoff_low}. A choice between them and the other NMC$|$LFP bilayers depends on
the prescribed lower bound on the plating-tendency metric, $\Psi$. The ranking also depended on charge rate: at 1C, LFP-only
delivered the highest areal capacity and all plotted values
of $\Psi$ remained positive.

These comparisons establish how cathode architecture affects
capacity vs plating margin under specified operating conditions.
The next subsection examines the concentration, potential and
overpotential fields to explain the differences between the
architectures.

\subsection{Coupled transport, reaction and overpotential mechanisms}\label{sec:electrolyte_and_overpotentials}

\begin{figure}[!htbp]
  \centering
  \maybegraphics[width=0.96\linewidth]{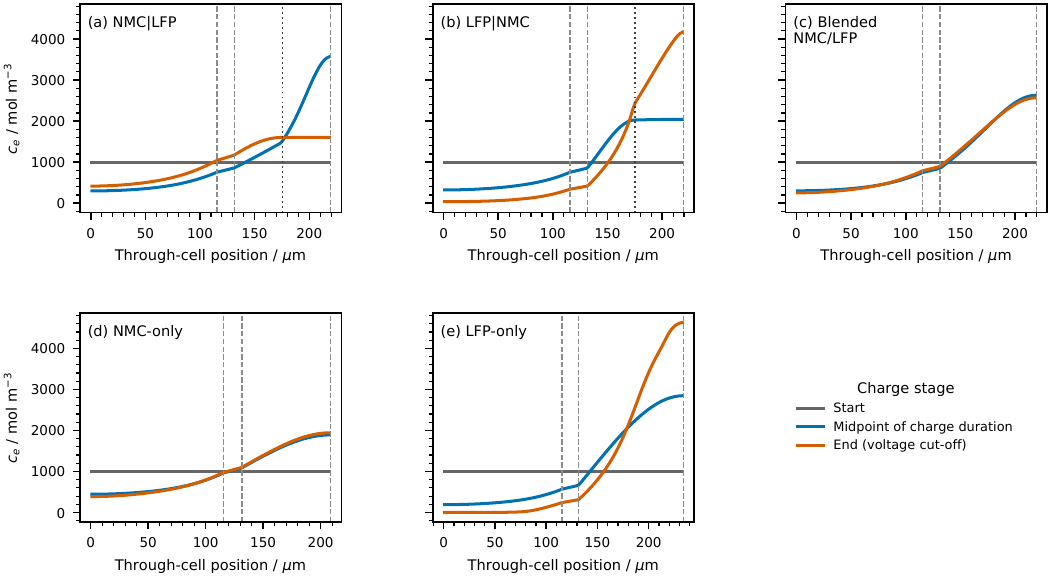}
  \caption{Through-thickness electrolyte concentration profiles during
2.5C charge for representative capacity-matched cathodes in the
low-loading scenario. Profiles are shown at $t=0$, $t=t_{\mathrm{end}}/2$ and $t=t_{\mathrm{end}}$, where $t_{\mathrm{end}}$ is the time at which the common \SI{4.2}{V} voltage cut-off is reached; its value differs between architectures. The bilayers use $f_{\mathrm{NMC}}=0.50$, and the
blended cathode uses $\omega_{\mathrm{NMC}}=0.50$. Dashed lines mark the electrode--separator boundaries and the positive current collector; dotted lines mark the internal interface in bilayer cathodes.}
  \label{fig:electrolyte_profiles}
\end{figure}

Figure~\ref{fig:electrolyte_profiles} shows through-thickness electrolyte concentration profiles for the five representative cathode architectures at low areal loading during 2.5C charge. Local electrolyte concentration affects electrolyte conductivity,
electrolyte diffusivity and exchange-current density, while
concentration gradients contribute to spatial variation in electrolyte
potential. At their respective charge-termination times, LFP-only
and LFP$|$NMC showed stronger electrolyte depletion in the negative
electrode and higher electrolyte concentrations near the positive
current collector than NMC-only.

The bilayer orientations also differed in their concentration
evolution. In NMC$|$LFP, the electrolyte concentration near the
positive current collector decreased between the midpoint of charge
and the voltage cut-off, whereas it increased in LFP$|$NMC.

\begin{figure}[!htbp]
  \centering
  \maybegraphics[width=0.98\linewidth]{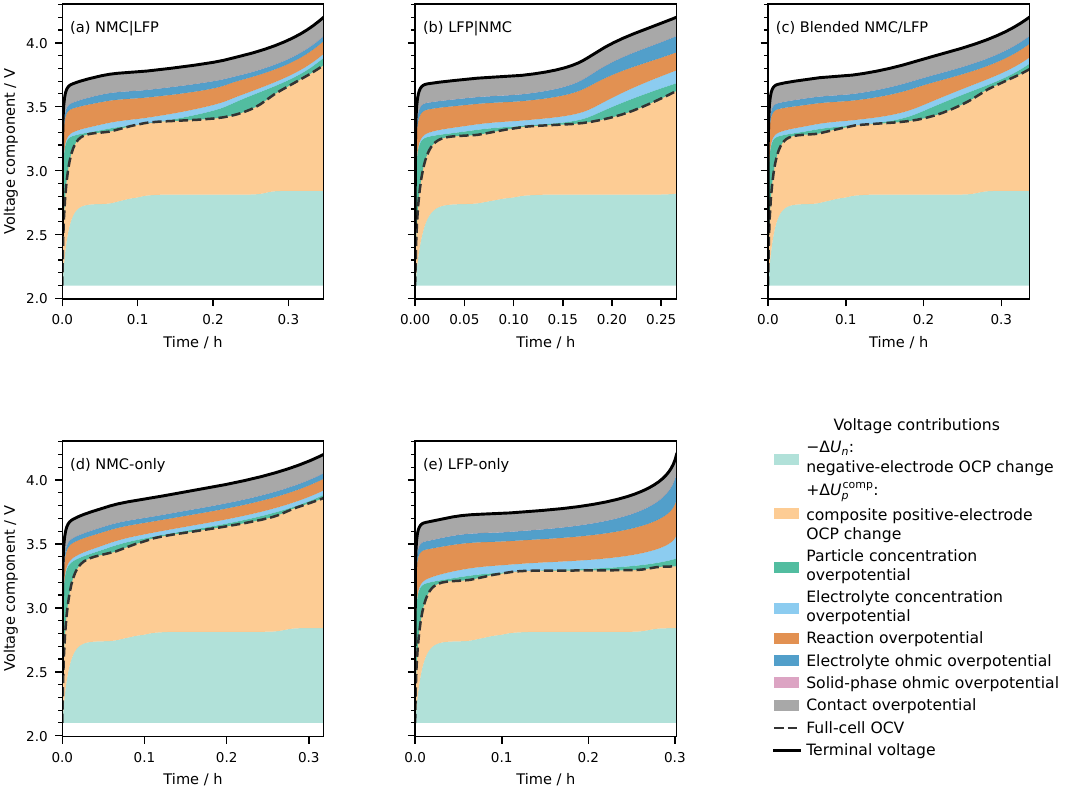}
  \caption{Voltage-component decomposition during 2.5C charge for
representative capacity-matched full cells in the low-loading
scenario. The bilayers use $f_{\mathrm{NMC}}=0.50$, and the blended
cathode uses $\omega_{\mathrm{NMC}}=0.50$. Legend signs denote
contributions to the reconstructed terminal voltage. The composite
positive-electrode OCP convention is shared with
Figure~\ref{fig:overpotential_summary}; its definition and
reconstruction residuals are given in Supplementary Section~S1.}
  \label{fig:voltage_components}
\end{figure}

The architecture-dependent electrolyte concentration fields were
accompanied by different voltage responses during charge. Figure~\ref{fig:voltage_components} decomposes the voltage response for representative low-loading cells. The decomposition separates OCP changes from reaction, particle
concentration, electrolyte concentration, electrolyte ohmic,
solid-phase ohmic and contact overpotentials. The voltage identity, the meaning of its components and the composite OCP reference used in this decomposition are described in Supplementary Section~S1. For LFP-only, the
reaction overpotential contribution increases markedly towards
charge termination.

\begin{figure}[!htbp]
  \centering
  \maybegraphics[width=0.98\linewidth]{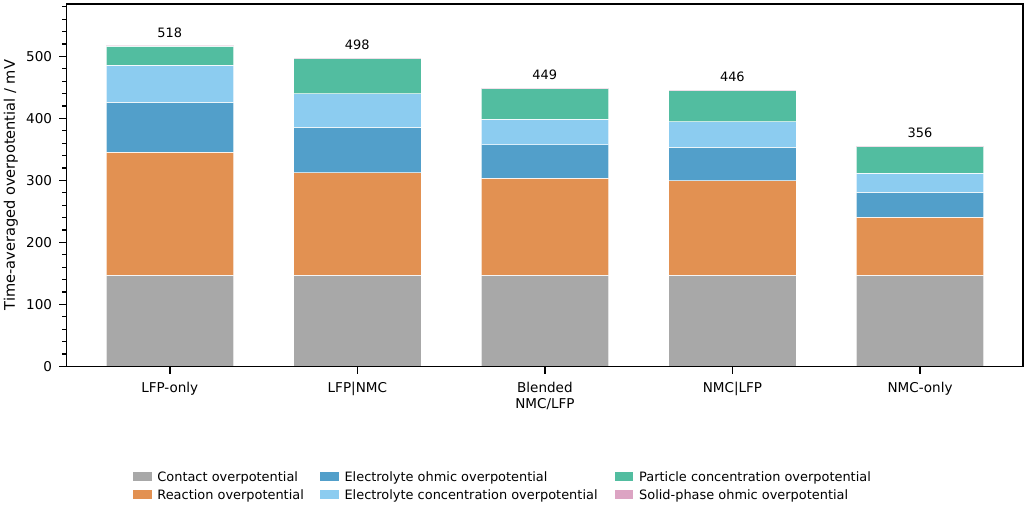}
  \caption{Time-averaged overpotential contributions during 2.5C charge
for representative capacity-matched low-loading cathodes, over the
common interval from the start of charge to a cumulative charged
capacity of $0.65Q_p^{\mathrm{th}}$. The bilayers use $f_{\mathrm{NMC}}=0.50$, and the blended cathode
uses $\omega_{\mathrm{NMC}}=0.50$. The stacked
segments show the contact, reaction, electrolyte ohmic, electrolyte
concentration, particle concentration and solid-phase ohmic
overpotentials; values above the bars give the total in mV. Architectures are ordered by
  decreasing total overpotential.}
  \label{fig:overpotential_summary}
\end{figure}

Figure~\ref{fig:overpotential_summary} compares the time-averaged
overpotential contributions over a common charge-progress interval,
from the start of charge to a cumulative charged capacity of
$0.65Q_p^{\mathrm{th}}$. This interval was reached by all five
representative architectures at 2.5C. The same composite reference
and contribution signs were used in
Figure~\ref{fig:voltage_components} and in these averages, as defined
in Supplementary Section~S1. 

Over this common charge-progress interval, the summed time-averaged
overpotential contributions decrease in the order LFP-only
(\SI{518}{mV}), LFP$|$NMC (\SI{498}{mV}), blended NMC/LFP
(\SI{449}{mV}), NMC$|$LFP
(\SI{446}{mV}), and NMC-only (\SI{356}{mV}). The contact contribution is identical in every case
(\SI{147}{mV}), because the applied current and contact resistance are
unchanged, and therefore does not explain the architecture ranking.
After excluding it, we find that reaction overpotential is the largest
contribution for every architecture, accounting for
44.8--53.6\% of the subtotal excluding contact overpotential. By contrast, the
solid-phase ohmic contribution remains below \SI{0.9}{mV}. 

On comparing the two bilayer orientations, we find that relative
to NMC$|$LFP, LFP$|$NMC has a \SI{51.9}{mV} larger time-averaged overpotential. Of this difference,  \SI{32.4}{mV} arises from the two electrolyte contributions
combined (\SI{19.2}{mV} electrolyte ohmic and
\SI{13.2}{mV} electrolyte concentration), \SI{12.9}{mV} from reaction
overpotential, \SI{6.45}{mV} from particle concentration overpotential
and \SI{0.15}{mV} from solid-phase ohmic overpotential. Over the full charge to the voltage cut-off, NMC$|$LFP delivered
\SI{3.40}{\mAhcmsq}, exceeding the capacities delivered by
LFP$|$NMC, NMC-only and the blended cathode by 30.6\%, 9.0\%
and 3.2\%, respectively. The larger electrolyte contributions for LFP$|$NMC can be
understood from the electrolyte current distribution and the
transport properties of the two material regions.
The electrolyte carries the full applied current at the
separator--positive-electrode interface, whereas its current
is zero at the positive current collector. During charge, the separator-facing layer therefore carries the net
ionic current from reactions deeper in the positive electrode
towards the separator. For the porosities and Bruggeman exponents used for the NMC
and LFP regions, the electrolyte transport efficiencies were 0.154 and 0.060, respectively. This dimensionless
factor multiplies the concentration-dependent bulk electrolyte
conductivity and diffusivity to give their effective values
within the porous electrode. At the same electrolyte concentration and temperature, the
effective conductivity and diffusivity in the NMC region were
therefore 2.5 times those in the LFP region;
their actual local values depend on the simulated
concentration field. Placing NMC adjacent to the separator therefore
provided a more conductive electrolyte pathway between the
separator and the deeper positive-electrode region. This
provides a physical explanation for the lower electrolyte
ohmic overpotential of NMC$|$LFP and, together with the
resulting concentration profiles, its lower electrolyte
concentration overpotential.

The reaction and particle concentration overpotentials were
also affected by these changes in electrolyte transport.
Local electrolyte concentration enters the exchange-current
density, while the local reaction current determines the
lithium flux at the particle surface. Changes in reaction
distribution therefore also change particle concentration
gradients and the associated particle concentration
overpotential. Reversing the bilayer altered these local
conditions even though the amounts of NMC and LFP were
unchanged. The differences in the overpotential contributions
thus reflect the coupled effects of transport, reaction
kinetics and the material OCP functions. Together with the
evolving utilisation of each material, these effects determine
when the terminal voltage reaches the upper cut-off and charging ends. 

Although NMC-only had a lower time-averaged total overpotential
than NMC$|$LFP, the full-cell OCV of NMC-only was higher than
that of NMC$|$LFP over much of the shared charge interval.
The terminal voltage depends on both the evolving full-cell
OCV and the instantaneous overpotential contributions.
NMC-only reached the upper voltage cut-off earlier and
therefore delivered less areal capacity than NMC$|$LFP.

The single-material comparison is consistent with the same
transport and kinetic considerations. Capacity matching
required an LFP-only cathode approximately \SI{103}{\micro\metre}
thick, compared with \SI{77}{\micro\metre} for NMC-only.
The LFP-only cathode therefore combined a longer electrolyte
transport path with lower electrolyte transport efficiency.
LFP also has a smaller reaction-rate constant,
although its smaller particles provided a larger active
surface area. These competing factors, together with the
local concentrations, determine the reaction overpotential.
Figure~\ref{fig:overpotential_summary} showed that the larger
total overpotential of LFP-only arose from its larger reaction,
electrolyte ohmic and electrolyte concentration contributions;
its particle concentration overpotential was smaller than
that of NMC-only. The larger time-averaged total overpotential of LFP-only
compared with NMC-only therefore cannot be explained simply
by the smaller solid diffusivity of LFP used in the model.

For the representative bilayers with $f_{\mathrm{NMC}}=0.50$
at low loading and 2.5C, NMC$|$LFP combined higher delivered
areal capacity with lower time-averaged total overpotential
than LFP$|$NMC. Lower electrolyte ohmic and electrolyte
concentration overpotentials accounted for most of this
overpotential difference. However, these time-averaged overpotentials quantify contributions to the
full-cell terminal voltage over
a common charge-progress interval, whereas the
plating-tendency metric, $\Psi$, identifies the minimum
local negative-electrode interfacial potential difference
over negative-electrode position and the entire charge
period. A lower time-averaged total overpotential therefore
does not, by itself, establish a larger plating margin.
Both delivered areal capacity and $\Psi$ must be evaluated
when comparing cathode architectures.

\subsection{Bilayer benefit depends on loading and operating condition}\label{sec:loading_dependence}

\begin{figure}[!htbp]
  \centering
  \maybegraphics[width=0.98\linewidth]{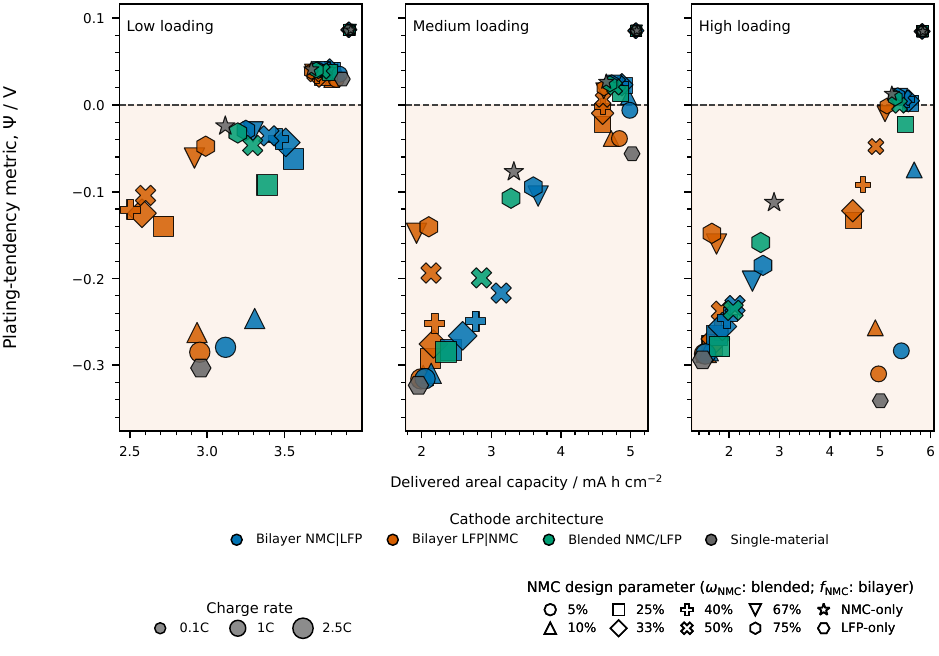}
 \caption{Capacity vs plating margin design maps for the low-,
medium- and high-loading scenarios in Table~\ref{tab:scenarios}.
Architectures are capacity-matched within each scenario at a target
N:P ratio of 1.15. The scenario-specific theoretical positive-electrode areal
capacity determines the 1C current.}
  \label{fig:scenarios}
\end{figure}

After establishing the coupled capacity vs plating margin response for the low-loading scenario, we next ask whether the same bilayer benefit persists as areal loading is increased. Across the loading scenarios, the theoretical positive-electrode
areal capacity and negative-electrode thickness increased together
while the target N:P ratio remained fixed. Since each scenario used
its own theoretical positive-electrode areal capacity ($Q_p^{\mathrm{th}}$) to define the 1C current, increasing loading
at a fixed C-rate also increased the applied current per unit area.
This comparison therefore includes both greater electrode thickness
and greater areal current, rather than varying thickness at a fixed
areal current. Figure~\ref{fig:scenarios} extends the design-map analysis from the low-loading scenario to the medium- and high-loading scenarios. 

Increasing areal loading at a fixed C-rate intensifies electrolyte
transport limitations and generally reduces the available plating
margin, as observed at 2.5C across the three loading scenarios. At 2.5C, selected NMC$|$LFP bilayers retained a delivered
areal capacity advantage over NMC-only at both low and medium
loading, although NMC-only provided the larger plating margin.
At high loading, this capacity advantage was lost: NMC-only
provided both the highest delivered areal capacity and the largest
plating margin. Increasing loading
therefore changed the comparison from a trade-off between higher
capacity and a smaller plating margin to one in which NMC-only
outperformed the bilayer cathodes on both measures. The bilayer benefit therefore depends on bilayer orientation, NMC
thickness fraction, charge rate and loading, and must be assessed
against the plating-margin constraint.

The results support three design rules. First, when C-rate is low, the delivered areal capacity of various architectures converges towards the theoretical positive-electrode areal capacity and the practical benefit of bilayering is small. 

Second, bilayer orientation and loading must be considered together.
For the representative bilayers with $f_{\mathrm{NMC}}=0.50$ at
low loading and 2.5C, NMC$|$LFP gave higher delivered areal capacity
and a larger plating margin than LFP$|$NMC. However, the capacity
advantage of selected NMC$|$LFP bilayers over NMC-only at low and
medium loading did not persist at high loading: at 2.5C, NMC-only
provided both the highest delivered areal capacity and the largest
plating margin among the sampled cathodes. The capacity maximum at 2.5C decreased from
\SI{3.67}{\mAhcmsq} at medium loading, obtained with NMC$|$LFP
at $f_{\mathrm{NMC}}=0.67$, to \SI{2.89}{\mAhcmsq} at high
loading, obtained with NMC-only. These values correspond to
72.2\% and 49.4\% of the respective theoretical positive-electrode
areal capacities. Despite the larger theoretical positive-electrode areal capacity
at high loading, the sampled capacity maximum at 2.5C was lower
than at medium loading. This trend is consistent with
increased polarisation associated with the greater electrode
thicknesses and higher applied current per unit area at a fixed
C-rate. 

Third, there was no single preferred cathode architecture across
the charge rates and loading scenarios studied. In the low-loading NMC$|$LFP sweep, the sampled capacity-maximising
NMC thickness fraction shifted from $f_{\mathrm{NMC}}=0.20$
at 2.5C to $f_{\mathrm{NMC}}=0.50$ at 3.5C. The role of the model is therefore not to identify a single best bilayer or blended cathode, but to determine which bilayer or blended cathodes provide a predicted advantage over single-material cathodes under specified operating conditions.

\section{Discussion}\label{sec:discussion}

\subsection{Cathode selection using design maps}\label{sec:discussion_no_universal_optimum}

The design maps show how the choice of cathode architecture depends
on the delivered areal capacity sought and the plating margin required. For example, in the
low-loading scenario at 2.5C, the NMC$|$LFP bilayer with
$f_{\mathrm{NMC}}=0.25$ provided both higher delivered areal capacity
and a larger plating margin than the LFP$|$NMC bilayer at the same
thickness fraction and the blended cathode with
$\omega_{\mathrm{NMC}}=0.25$ (Figure~\ref{fig:tradeoff_low}).

A trade-off arises when the higher-capacity NMC$|$LFP bilayers are
compared with NMC-only under the same conditions: their capacity
advantage is accompanied by a smaller plating margin. Within the
NMC$|$LFP series in Figure~\ref{fig:tradeoff_low}, increasing
$f_{\mathrm{NMC}}$ from 0.25 to 0.75 across the sampled values
increased the plating margin while reducing delivered areal capacity.
The benefits of NMC$|$LFP therefore depend on both the NMC
thickness fraction and the cathode architecture used for comparison.

\subsection{Implications for blended- and bilayer-cathode design and manufacturing}\label{sec:discussion_manufacturing}

Manufacturing blended and bilayer cathodes requires control of how
the two active materials are incorporated into the positive electrode.
This includes their relative amounts and distribution in blended
cathodes, and individual layer thicknesses and bilayer orientation
in bilayer cathodes. Their practical value should therefore be judged
by whether the capacity vs plating margin benefit over single-material
cathodes justifies the additional processing complexity and
manufacturing controls. The present simulations suggest three
practical design implications.

First, single-material, blended and bilayer cathodes should be
compared at matched theoretical positive-electrode areal capacity,
the same N:P ratio and the same operating condition. Otherwise,
an apparent architecture benefit may reflect differences in
theoretical positive-electrode areal capacity or N:P ratio. 

Second, the bilayer NMC thickness fraction,
$f_{\mathrm{NMC}}$, and the blended-cathode NMC interpolation
parameter, $\omega_{\mathrm{NMC}}$, should be treated as
continuous design variables. At a specified charge rate and
loading, their values should be selected to maximise delivered
areal capacity while satisfying the prescribed lower bound on
$\Psi$. The present sweeps identify sampled capacity maxima,
which can guide subsequent optimisation over the continuous
design space.

Third, bilayer orientation should be selected together with the
NMC thickness fraction. Comparing NMC$|$LFP and LFP$|$NMC
at the same NMC thickness fraction and operating condition
identifies the effect of material order. When selecting the
preferred bilayer, however, the thickness fraction should be
allowed to vary for each orientation. The importance of electrolyte
transport in the orientation comparison also motivates
characterising the electrolyte transport efficiency
of manufactured layers.

These implications also motivate applying the framework to other
material pairs with different OCP functions, reaction kinetics and
transport properties. The aim would be to identify when blended or
bilayer cathodes provide a capacity vs plating margin advantage over
the corresponding single-material cathodes. Future optimisation
could include limits on individual layer thicknesses, total
positive-electrode thickness and achievable porosity, together with
restrictions imposed by the coating process. This would help select
candidate cathodes for experimental investigation on the basis of
both predicted electrochemical performance and practical
manufacturing requirements.

\subsection{Limitations and future scope}\label{sec:discussion_limitations}

The present framework provides quantitative comparisons of capacity
vs plating margin, but its full-cell predictions require experimental
validation. First, the plating-tendency metric is thermodynamic:
$\Psi<0$ indicates a tendency for lithium deposition, but the model
does not include plating and stripping kinetics, dead-lithium
formation or the associated irreversible loss of lithium inventory. Adding lithium-plating kinetics would enable predictions of plating
current and plated-lithium inventory~\cite{Yang2017}; the additional
parameters would require calibration and the resulting predictions
would require experimental validation. Second, the
simulations are isothermal and do not capture temperature changes
or their effects on transport, reaction kinetics and lithium-plating
tendency. Third, the design variables were sampled discretely, so
the reported capacity maxima apply to the sampled cathodes and
operating conditions.

The most important experimental next step is a targeted validation of the design rules predicted here. The present full-cell calculation combines the multilayer NMC/LFP framework with a negative-electrode parameter set, and the resulting trends could be tested using full cells. Such experiments would test the predicted rate-dependent capacity-maximising NMC thickness fraction, the orientation dependence of NMC$|$LFP versus LFP$|$NMC, and the separation between the maximum-capacity design and the maximum-plating-margin design. Contact resistance, tortuosity and effective transport parameters may vary with coating process and layer interface quality, so measuring these quantities would allow the model to be updated from a screening tool into a quantitatively predictive design tool. The assumed porosity and electrolyte transport
efficiency of blended cathodes should be checked against measurements on manufactured
electrodes. 

The computational workflow also provides a route to extending the
present sampled comparisons. The same PyBaMM implementation can be
coupled to automated search tools, such as PyBOP, to maximise
delivered areal capacity subject to a prescribed lower bound on
the plating-tendency metric, $\Psi\geq\Psi_{\min}$, and
manufacturability constraints~\cite{Planden2025PyBOP}.

\section{Conclusions}\label{sec:conclusions}

We extended the multilayer Doyle--Fuller--Newman framework to compare
capacity-matched NMC-only and LFP-only single-material cathodes with
blended and bilayer cathodes in full cells with a graphite negative
electrode. Evaluating delivered areal capacity and the plating-tendency
metric together showed that changing the cathode architecture can
alter the negative-electrode plating margin even when the
negative-electrode design is unchanged within a loading scenario.

At low loading and 2.5C, selected NMC$|$LFP bilayers and all three
sampled blended cathodes delivered higher areal capacity than either
single-material cathode, although NMC-only provided the largest
plating margin. The NMC$|$LFP thickness-fraction sweep gave a sampled
capacity maximum of \SI{3.58}{\mAhcmsq} at
$f_{\mathrm{NMC}}=0.20$. This capacity corresponded to 91.2\% of the theoretical
positive-electrode areal capacity and exceeded those of NMC-only
and the best sampled blended cathode by 14.7\% and 5.6\%, respectively. The sampled
capacity-maximising NMC thickness fraction shifted to
$f_{\mathrm{NMC}}=0.50$ at 3.5C.

For the representative bilayers with $f_{\mathrm{NMC}}=0.50$ at
low loading and 2.5C, NMC$|$LFP had a \SI{51.9}{mV} lower
time-averaged total overpotential than LFP$|$NMC over the common
charge-progress interval. Lower electrolyte ohmic and electrolyte
concentration overpotentials accounted for \SI{32.4}{mV} of this
difference. Placing NMC adjacent to the separator provided higher electrolyte
transport efficiency in the layer carrying net ionic current from
the deeper positive-electrode region towards the separator during
charge. 

At 2.5C, the capacity advantage of selected NMC$|$LFP bilayers over
NMC-only persisted at medium loading but was lost at high loading,
where NMC-only provided both the highest delivered areal capacity
and the largest plating margin among the sampled cathodes.
Increasing loading at a fixed C-rate increased both electrode
thicknesses and the applied current per unit area.


Bilayers with a thin separator-facing NMC layer improved both
delivered areal capacity and plating margin relative to LFP-only
in selected fast-charge cases at low and medium loading.
Together with the comparisons against NMC-only, this shows that
capacity and plating margin need not be competing objectives: whether they improve together depends on the cathodes being
compared and the operating conditions.

The design maps provide a basis for selecting cathode architecture
and its design parameters through joint assessment of delivered
areal capacity and plating margin. With appropriate
parameterisation and validation, this assessment can be extended
to other active-material pairs and electrode architectures.
Candidate cathodes can then be investigated experimentally and
further optimised to account for manufacturing constraints.

\section*{Data and code availability}
The model and simulations were developed in a Jupyter notebook using PyBaMM. \url{https://github.com/fiyanshu7/Multilayer-and-blended-DFN.git}

\section*{Author  contributions}
F.K. implemented the full-cell model, performed the simulations and analysis, prepared the figures, and wrote the original draft. C.P., P.G., and J.C. contributed to scientific discussions and reviewed and edited the manuscript.

\section*{Declaration of interests}
The authors declare no competing interests.

\section*{Acknowledgements}
This work was supported by the Faraday Institution through the
NEXTRODE project [grant number FIRG066].

For open access, the authors have applied a Creative Commons
Attribution (CC BY) licence to any Author Accepted Manuscript
arising from this submission.

\bibliographystyle{unsrtnat}
\bibliography{references}

\end{document}


\onehalfspacing
\maketitle

\section{Voltage-component decomposition and common-progress averaging}
\label{sec:voltage_decomposition}

This analysis concerns the five representative cathode architectures
at low loading and 2.5C: NMC-only, LFP-only, the two bilayer
orientations with $f_{\mathrm{NMC}}=0.50$, and the blended cathode
with $\omega_{\mathrm{NMC}}=0.50$.
For cathodes containing both active materials, the composite
positive-electrode reference used weights proportional to the
active-material volume per unit electrode area:
\[
w_i =
\frac{\displaystyle\int_{x_{\mathrm{sp}}}^{x_{\mathrm{pc}}}
\varepsilon_{s,p,i}(x)\,\mathrm{d}x}
{\displaystyle\sum_{j\in\{\mathrm{NMC},\mathrm{LFP}\}}
\int_{x_{\mathrm{sp}}}^{x_{\mathrm{pc}}}
\varepsilon_{s,p,j}(x)\,\mathrm{d}x}.
\]
Here, $i$ denotes NMC or LFP and $\varepsilon_{s,p,i}$ is its local
active-material volume fraction. The integration limits are
$x_{\mathrm{sp}}=L_n+L_s$ and
$x_{\mathrm{pc}}=L_n+L_s+L_p$.

The same weights were applied to the phase-specific positive-electrode
bulk OCP, particle concentration overpotential and reaction
overpotential. The battery-wide electrolyte concentration,
electrolyte ohmic, solid-phase ohmic and contact contributions were
retained from the PyBaMM voltage identity with their signs as
contributions to terminal voltage.
For the representative two-active-material cathodes,
$w_{\mathrm{NMC}}=0.4803$ and $w_{\mathrm{LFP}}=0.5197$.

Writing $U_{p,i}^{\mathrm{bulk}}$ for the bulk OCP reference of positive-electrode material $i$ and $U_n^{\mathrm{bulk}}$ for the graphite bulk OCP reference, the composite full-cell reference is
\[
U_{\mathrm{OCV}}^{\mathrm{comp}}(t)
=\sum_{i\in\{\mathrm{NMC},\mathrm{LFP}\}}
w_i U_{p,i}^{\mathrm{bulk}}(t)-U_n^{\mathrm{bulk}}(t).
\]
The reconstructed terminal voltage is written as
\begin{align*}
V_{\mathrm{rec}}(t)
&=U_{\mathrm{OCV}}^{\mathrm{comp}}(t)
+\eta_{\mathrm{particle}}(t)
+\eta_{\mathrm{reaction}}(t)\\
&\quad+\eta_{\mathrm{e,conc}}(t)
+\eta_{\mathrm{e,ohm}}(t)
+\eta_{\mathrm{s,ohm}}(t)
+\eta_{\mathrm{contact}}(t).
\end{align*}
Each $\eta$ denotes its signed contribution to terminal voltage. The particle concentration contribution accounts for differences between particle-surface and bulk OCPs, while the reaction contribution accounts for electrode reaction overpotentials. The electrolyte concentration and electrolyte ohmic contributions describe the concentration-dependent and resistive parts of the electrolyte potential difference. The solid-phase ohmic and contact contributions account for resistance within the solid phases and the lumped contact resistance, respectively. The phase-specific positive-electrode bulk OCP, particle concentration and reaction contributions use the material weights defined above; the corresponding negative-electrode contributions are retained in the full-cell terms.

The composite OCV is a reporting convention for decomposing the
two-active-material response rather than a uniquely measurable
thermodynamic OCV. The combined OCV--particle--reaction voltage block
and the reconstructed terminal voltage are invariant under the
consistent construction. The maximum absolute reconstruction residual
across the five representative architectures was $\approx2.5\times10^{-5}$ mV.

For comparisons over a common charge-progress interval, the cumulative charged capacity was
defined as
\[
Q_{\mathrm{chg}}(t)=
\frac{1000}{3600A_{\mathrm{elec}}}
\int_0^t |I(t')|\,\mathrm{d}t'.
\]

Here, $I$ is the cell current in A, $t$ is time in s and
$A_{\mathrm{elec}}$ is the electrode area in cm$^2$, so that
$Q_{\mathrm{chg}}$ is expressed in mA h cm$^{-2}$. For component $j$, $\eta_j(t)$ denotes its signed contribution
to terminal voltage. Its time average was calculated as
\[
\bar{\eta}_j = \frac{1}{t_{0.65}}
\int_0^{t_{0.65}} \eta_j(t)\,\mathrm{d}t,
\qquad
\frac{Q_{\mathrm{chg}}(t_{0.65})}{Q_{\mathrm p}^{\mathrm{th}}}=0.65.
\]
Here, $t_{0.65}$ satisfies
$Q_{\mathrm{chg}}(t_{0.65})/Q_p^{\mathrm{th}}=0.65$.
The smallest final charge progress reached by the five representative
architectures was approximately 0.664. The reporting limit was
selected as the largest multiple of 0.05 below this value, giving
$t_{0.65}=936~\mathrm{s}$ for these 2.5C comparisons.

\begin{table*}[p]
\centering
\scriptsize
\caption{NMC and LFP parameters used in the positive-electrode
model. The superscript ``ref'' denotes the corresponding single-material
reference-electrode value. The electrolyte tortuosity factors and transport
efficiencies are derived from
$\tau_{e,i}^{\mathrm{ref}}=(\varepsilon_{e,i}^{\mathrm{ref}})^{1-b_i}$
and $B_{e,i}^{\mathrm{ref}}=\varepsilon_{e,i}^{\mathrm{ref}}/
\tau_{e,i}^{\mathrm{ref}}=(\varepsilon_{e,i}^{\mathrm{ref}})^{b_i}$.}
\label{tab:supp_positive_parameters}

\begin{tabularx}{\textwidth}{@{}Y c C C l Y@{}}
\toprule
Quantity & Symbol & NMC & LFP & Unit & Source or remark \\
\midrule
Reference porosity
& $\varepsilon_{e,i}^{\mathrm{ref}}$
& 0.31
& 0.26
& --
& Experimental/prior-study~\cite{Tredenick2024} \\

Reference active-material volume fraction
& $\varepsilon_{s,i}^{\mathrm{ref}}$
& 0.58
& 0.63
& --
& Calculated as $1-\varepsilon_{e,i}^{\mathrm{ref}}-0.11$ \\

Electrolyte Bruggeman exponent
& $b_i$
& 1.60
& 2.10
& --
& NMC: literature; LFP: fitted to half-cell data \\

Reference electrolyte tortuosity factor
& $\tau_{e,i}^{\mathrm{ref}}$
& 2.02
& 4.35
& --
& Calculated from porosity and $b_i$ \\

Reference electrolyte transport efficiency
& $B_{e,i}^{\mathrm{ref}}$
& 0.154
& 0.060
& --
& Calculated from porosity and $b_i$ \\

Particle radius
& $R_i$
& 4.94
& 0.43
& \si{\micro\meter}
& Prior characterisation~\cite{Tredenick2024} \\

Solid-state diffusivity
& $D_{s,i}$
& $4.0\times10^{-14}$
& $3.0\times10^{-16}$
& \si{\meter\squared\per\second}
& Tredenick et al.~\cite{Tredenick2024} \\

Maximum solid concentration
& $c_{s,i}^{\max}$
& $4.87\times10^{4}$
& $2.28\times10^{4}$
& \si{\mole\per\meter\cubed}
& Tredenick et al.~\cite{Tredenick2024} \\

Reaction-rate constant
& $k_i$
& $1.0\times10^{-10}$
& $8.0\times10^{-13}$
& $\mathrm{m^{2.5}\,mol^{-0.5}\,s^{-1}}$
& Tredenick et al.~\cite{Tredenick2024} \\

Electronic conductivity
& $\sigma_{s,p,i}$
& 5.0
& 5.0
& \si{\siemens\per\meter}
& Tredenick et al.~\cite{Tredenick2024} \\

Charged-state stoichiometry
& $\theta_i^{\mathrm{charged}}$
& 0.2497
& 0.0011
& --
& Calculated here \\

Discharged-state stoichiometry
& $\theta_i^{\mathrm{discharged}}$
& 0.9214
& 0.9979
& --
& Calculated here from the full-cell lower-voltage endpoint \\

Usable stoichiometry window
& $\Delta \theta_i$
& 0.6717
& 0.9968
& --
& Calculated here as $\theta_i^{\mathrm{discharged}}-\theta_i^{\mathrm{charged}}$ \\
\bottomrule
\end{tabularx}
\end{table*}

\clearpage

\begin{table*}[p]
\centering
\scriptsize
\caption{Common cell, electrolyte, operating and low-loading
capacity-matching parameters. The 1C current is calculated from the theoretical
positive-electrode areal capacity and the electrode area. The contact
resistance is the cell-level lumped value used in the PyBaMM model.}
\label{tab:supp_common_parameters}

\begin{tabularx}{\textwidth}{@{}Y c c l Y@{}}
\toprule
Quantity & Symbol & Value & Unit & Source or remark \\
\midrule
Separator thickness
& $L_s$
& 16
& \si{\micro\meter}
& Experimental setup \cite{Tredenick2024} \\

Separator porosity
& $\varepsilon_{e,s}$
& 0.45
& --
& Experimental setup \cite{Tredenick2024} \\

Separator Bruggeman exponent
& $b_s$
& 1.50
& --
& Tredenick et al.~\cite{Tredenick2024} \\

Separator tortuosity factor
& $\tau_{e,s}$
& 1.49
& --
& $\varepsilon_{e,s}^{1-b_s}$ \\

Separator transport efficiency
& $B_{e,s}$
& 0.30
& --
& $\varepsilon_{e,s}^{b_s}$ \\

Initial electrolyte concentration
& $c_{e,0}$
& 1000
& \si{\mole\per\meter\cubed}
& Tredenick et al.~\cite{Tredenick2024} \\

Cation transference number
& $t_+^0$
& 0.37
& --
& Tredenick et al.~\cite{Tredenick2024} \\

Thermodynamic factor
& $\chi$
& 1.0
& --
& Present model assumption \\

Temperature
& $T$
& 293.15
& \si{\kelvin}
& Isothermal simulations \\

Lumped contact resistance
& $R_{\mathrm c}$
& 9.75
& \si{\ohm}
& Tredenick et al.~\cite{Tredenick2024} \\

Lower cell-voltage cut-off
& $V_{\min}$
& 2.10
& \si{\volt}
& Charge/discharge protocol \\

Upper cell-voltage cut-off
& $V_{\max}$
& 4.20
& \si{\volt}
& Charge/discharge protocol \\

Electrode area
& $A_{\mathrm{elec}}$
& 1.54
& \si{\centi\meter\squared}
& Corresponds to a \SI{14}{\milli\meter}-diameter electrode \\

Theoretical positive-electrode areal capacity
& $Q_p^{\mathrm{th}}$
& 3.92
& \si{\mAhcmsq}
& Calculated reference capacity for this study \\

Theoretical negative-electrode areal capacity
& $Q_n^{\mathrm{th}}$
& 4.51
& \si{\mAhcmsq}
& Calculated by present capacity matching \\

Negative-electrode thickness
& $L_n$
& 115.5
& \si{\micro\meter}
& Calculated by present capacity matching \\

Negative-to-positive capacity ratio
& N:P
& 1.15
& --
& Specified target in this study \\

1C current
& $I_{1\mathrm C}$
& 6.03
& \si{\milli\ampere}
& Calculated as $Q_p^{\mathrm{th}}A_{\mathrm{elec}}/(1\,\mathrm{h})$ \\

Negative-electrode stoichiometry in the charged state
& $\theta_n^{\mathrm{charged}}$
& 0.833
& --
& Specified here for the start of discharge \\

Negative-electrode stoichiometry in the discharged state
& $\theta_n^{\mathrm{discharged}}$
& 0.002
& --
& Specified here for the start of charge \\
\bottomrule
\end{tabularx}
\end{table*}

\clearpage

\begin{landscape}
\begin{table}[p]
\centering
\scriptsize
\caption{Blended-cathode properties calculated using the
active-material-volume, porosity and Bruggeman-exponent
interpolation rules in main-text Section~2.5. Here,
$\omega_{\mathrm{NMC}}$ is the blended-cathode NMC interpolation parameter,
whereas $\chi_{\mathrm{NMC}}^{\mathrm{AM}}$ is the NMC share
of the total blended active-material volume.}
\label{tab:supp_blended_parameters}

\begin{tabular}{@{}c c c c c c c c@{}}
\toprule
$\omega_{\mathrm{NMC}}$
& $\varepsilon_{s,\mathrm{NMC}}^{\mathrm{blend}}$
& $\varepsilon_{s,\mathrm{LFP}}^{\mathrm{blend}}$
& $\chi_{\mathrm{NMC}}^{\mathrm{AM}}$
& $\varepsilon_{e,\mathrm{blend}}$
& $b_{\mathrm{blend}}$
& $\tau_{e,\mathrm{blend}}$
& $B_{e,\mathrm{blend}}$
\\
\midrule
0.25 & 0.145 & 0.471 & 0.236 & 0.274 & 1.96 & 3.46 & 0.0794 \\
0.50 & 0.290 & 0.314 & 0.480 & 0.286 & 1.83 & 2.82 & 0.101  \\
0.75 & 0.435 & 0.157 & 0.735 & 0.298 & 1.71 & 2.36 & 0.126  \\
\bottomrule
\end{tabular}
\end{table}
\end{landscape}

\clearpage

\begin{table*}[p]
\centering
\small
\caption{Numerical settings used in the full-cell calculations.
The positive-electrode mesh was refined for bilayer NMC
thickness-fraction sweeps to resolve thin NMC or LFP regions.
The quantities $N_x$ and $N_r$, with the indicated region or material
subscripts, denote through-thickness and particle-radial mesh-point
counts, respectively.}
\label{tab:supp_numerical_settings}

\begin{tabularx}{\textwidth}{@{}Y c Y@{}}
\toprule
Setting & Value & Remark \\
\midrule
PyBaMM version
& 25.10.2
& Model construction, discretisation and solution \cite{Sulzer2021} \\

Model
& DFN / M-DFN
& Two positive-electrode particle phases where required \\

Solver
& IDAKLU
& SUNDIALS IDAS differential--algebraic solver interface
\cite{Hindmarsh2005SUNDIALS} \\

Relative solver tolerance
& $10^{-6}$
& All simulations \\

Absolute solver tolerance
& $10^{-6}$
& All simulations \\

Negative-electrode through-thickness points
& $N_{x,n}=61$
& Standard mesh \\

Separator through-thickness points
& $N_{x,s}=21$
& Standard mesh \\

Positive-electrode through-thickness points
& $N_{x,p}=41$
& Standard architecture comparisons \\

Negative-particle radial points
& $N_{r,n}=50$
& Standard mesh \\

NMC-particle radial points
& $N_{r,p,\mathrm{NMC}}=60$
& NMC particle phase \\

LFP-particle radial points
& $N_{r,p,\mathrm{LFP}}=60$
& LFP particle phase \\

Positive-electrode points in bilayer NMC thickness-fraction sweeps
& $N_{x,p}=80$--$200$
& Adaptive refinement according to the thinnest bilayer region \\

Electrolyte transport-efficiency submodel
& Explicit tortuosity factor
& $B_{e,k}=\varepsilon_{e,k}/\tau_{e,k}$ \\

Electrolyte-property regularisation threshold
& $c_e=\SI{4200}{\mole\per\meter\cubed}$
& Smooth high-concentration regularisation of $D_e$ and $\kappa_e$ \\
\bottomrule
\end{tabularx}
\end{table*}

\clearpage

\bibliographystyle{unsrtnat}
\bibliography{references}